\documentclass[pdflatex,sn-mathphys-num]{sn-jnl}

\usepackage{graphicx}%
\usepackage{multirow}%
\usepackage{amsmath,amssymb,amsfonts}%
\usepackage{amsthm}%
\usepackage[title]{appendix}%
\usepackage{xcolor}%
\usepackage{textcomp}%
\usepackage{manyfoot}%
\usepackage{upgreek}
\usepackage{booktabs}%
\usepackage{algorithm}%
\usepackage{algorithmicx}%
\usepackage{algpseudocode}%
\usepackage{listings}%

\theoremstyle{thmstyleone}%
\theoremstyle{thmstyletwo}%

\theoremstyle{thmstylethree}%

\begin{document}

\title{Ion-stimulated mycelium growth enhances bond strength for bio-hybrid systems}


\author*[1,2,3]{\fnm{Evgueni} \sur{Filipov}}\email{filipov@umich.edu}

\author[1]{\fnm{Vaibhavi} \sur{Chidella}}\email{chvaibhu@umich.edu }

\author[1]{\fnm{Kwanwoo} \sur{Yi}}\email{kwyi@umich.edu }

\author[3]{\fnm{Romy} \sur{Kaiser}}\email{romy.kaiserstyle@gmail.com}

\author[4]{\fnm{Jon} \sur{Marles-Wright}}\email{jon.marles-wright1@newcastle.ac.uk }

\author[3]{\fnm{Ben} \sur{Bridgens}}\email{ben.bridgens@newcastle.ac.uk }

\author[3]{\fnm{Jane} \sur{Scott}}\email{jane.scott@newcastle.ac.uk }

\affil*[1]{\orgdiv{Department of Civil and Environmental Engineering}, \orgname{University of Michigan}, \orgaddress{\street{2350 Hayward St.}, \city{Ann Arbor}, \postcode{48109}, \state{MI}, \country{United States}}}

\affil[2]{\orgdiv{Department of Mechanical Engineering}, \orgname{University of Michigan}, \orgaddress{\street{2350 Hayward St.}, \city{Ann Arbor}, \postcode{48109}, \state{MI}, \country{United States}}}

\affil[3]{\orgdiv{School of Architecture, Planning and Landscape}, \orgname{Newcastle University}, \orgaddress{\city{Newcastle upon Tyne}, \postcode{NE1 7RU}, \country{United Kingdom}}}

\affil[4]{\orgdiv{Centre for Bacterial Cell Biology}, \orgname{Newcastle University}, \orgaddress{\city{Newcastle upon Tyne}, \postcode{NE1 7RU}, \country{United Kingdom}}}


\abstract{
Mycelium-bound composites grown on lignocellulosic waste are renewable, lightweight, and biodegradable, but have low strength and stiffness. The most direct path to improved performance is embedding functional reinforcement, yet such bio-hybrids are limited by the strength of the mycelium-to-inclusion bond, which has never been measured. Here, we quantify the unaltered bond strength of a white-rot fungus grown around 44 embedded materials, without hot pressing or chemical modification. Mycelium bonds with every material tested. Across woods, textiles, polymers, and ceramics, the bond strength falls within a 10–50~kPa band, set by the strength of the composite rather than the interface. By contrast, bonds with copper, zinc, nickel, their alloys, and mild steels reach 100–260~kPa. These metals stimulate dense localized growth at the interface: the fungus acidifies its surroundings, etches the metal, and transports ions, concentrating them more than tenfold above initial levels. Titanium and stainless steel, which passivate rather than release ions, show no enhancement. Pre-soaking inclusions in copper sulfate can stimulate localized growth, establishing ion placement as a design lever for programming bond strength within these composites. Finally, we demonstrate a 2.4~m load-bearing beam and a water-retaining window, establishing a foundation for structural and functional bio-hybrids at scale.

}




\maketitle

\subsection*{Introduction}\label{sec1}

Mycelium-bound composites (MBCs) produced by cultivating fungal mycelium on lignocellulosic agricultural waste have emerged as a compelling class of sustainable materials that transform low-value biological byproducts into functional solids through growth rather than energy-intensive manufacturing \cite{camilleri_mycelium-based_2025, elsacker_comprehensive_2020, liadi2026biomass, alaneme_mycelium_2023}. Unlike conventional synthetic materials, MBCs are fully biodegradable, derived from renewable feedstocks, store biogenic carbon, and have the capacity for self-healing, positioning them as promising alternatives to plastics, foams, and cementitious materials \cite{camilleri_mycelium-based_2025, jin_towards_2025, elsacker_selfhealing_2023, elsacker_taxonomy_2025}. In architecture and construction, which together account for over a third of global carbon emissions and nearly half of all material extraction \cite{unep_buildings_2026}, these MBCs can replace insulation, acoustic panels, masonry walls, formwork, and potentially load-bearing components \cite{alaneme_mycelium_2023, jin_towards_2025, hudak_built_2026}. Comparable disruptive opportunities exist in packaging, automotive systems, furniture, and consumer goods, where lightweight and biodegradable alternatives are urgently needed \cite{abhijith_sustainable_2018, amobonye_fungal_2023}. Despite the potential, the mechanical properties of MBCs have remained modest, and can vary substantially with different fungal strains, substrate compositions, growth conditions, and post-processing \cite{jones_inherent_2018, elsacker_mechanical_2019, schoder_effects_2024, soh_woodpile_2023, chan_mechanical_2021}. Improvements have come from substrate additives \cite{elsacker_mechanical_2021, elsacker_functional_2022, kaiser_bioknit_2023}, densification \cite{elsacker_mechanical_2019, gaff_functionality_2024, elahi2026experimental}, and controlled internal architecture \cite{saez_enhancing_2024, rigobello_compressive_2022, sharma_3d_2025}. The most direct and practical path to improved structural performance, however, is by reinforcing MBCs with flexible textiles or solid inclusions to create a \textit{bio-hybrid system}. Textile and knitted formwork reinforcements provide tensile capacity while simultaneously serving as permeable growth membranes \cite{kaiser_bioknit_2023, amudhan_enhancing_2025}, and solid reinforcements such as wood bars and external veneers have shown improvements in some cases \cite{jiang_bioresin_2019, ozdemir_wood-veneer_2022, rossi_upscaling_2024, dessi-olive_strategies_2022}. Yet across the reinforcement literature, results are strikingly variable and improvements are inconsistent \cite{womer_hybridizations_2023}, pointing to a critical underlying factor: reinforcement can only be as strong as the bond between the MBC and the reinforcing components, and that bond has yet to be systematically characterized.

While the bonding mechanisms of mycelium are attracting attention, knowledge remains confined to a narrow set of conditions and predominantly organic materials. The most studied case, hot-pressed wood veneer systems, reveals that bonding involves mechanical interlocking, hydrogen bonding from enzymatically produced proteins and carbohydrates, and thermally-driven lignin repolymerization \cite{sun_functionality_2020, cheng_investigation_2025, sun_closer_2024, sun2025progress}. Mycelium bonding with cellulose-based textiles has shown physical entanglement and interfacial hydrogen bonding as the governing mechanisms \cite{xu_biotextiles_2025}. The related concept of biowelding, where mycelium is bonded to mycelium across a joint interface, has shown that geometry and surface treatments influence bond strength \cite{saez_binding_2022, raslan_biowelding_2025, bai_biowelding_2026}. What remains entirely uncharacterized is the \textit{unaltered bonding} of mycelium, where the fungus grows and bonds naturally without applied heat or external modification. This gap matters not only for reinforcement in bio-hybrids, but more broadly for any application where MBCs are integrated with other engineered components. Among inorganic materials, metals present a particularly compelling open question: while mycelium has been shown to colonize metal surfaces under assisted conditions \cite{soh_mycelium_metal_2024}, no bond strength has been measured, and growth of MBCs alongside metals remains unexplored. This metal-mycelium interaction is intriguing given that metal ions occupy a dual role in fungal biology, where at high concentrations they are well-established fungicides \cite{robinson_fungal_metal_2021}, yet at low concentrations are essential micro-nutrients for enzymatic function and hyphal development \cite{guillen_copper_2008}.

Here, we address the underlying gaps by characterizing the unaltered bonding of a white-rot fungus grown in beech sawdust with a broad spectrum of embedded materials, without hot pressing, external modification, or added nutrients. Unaltered bonding is both the practical case, where hot pressing is infeasible at large scales, and the informative case, isolating the biological contribution from the thermally-driven chemistry of prior work. We find that mycelium bonds universally with all tested materials, and that bond strength with selected metals is an order of magnitude greater, driven by ion-stimulated mycelium growth. We further show that ion-stimulated bonding can be deliberately harnessed to engineer composite properties, and demonstrate the practical utility of mycelium bonding through bio-hybrid systems, including a load-bearing beam and a functional enclosure that resists water permeation. These findings establish a quantitative foundation for mycelium bonding and reveal ion placement as a design lever for engineering bio-hybrid interfaces.

\subsection*{Mycelium bonding with different materials}\label{subsec2.1}
\begin{figure}[h]
\centering
\makebox[\textwidth]{\includegraphics[width=1.525\textwidth]{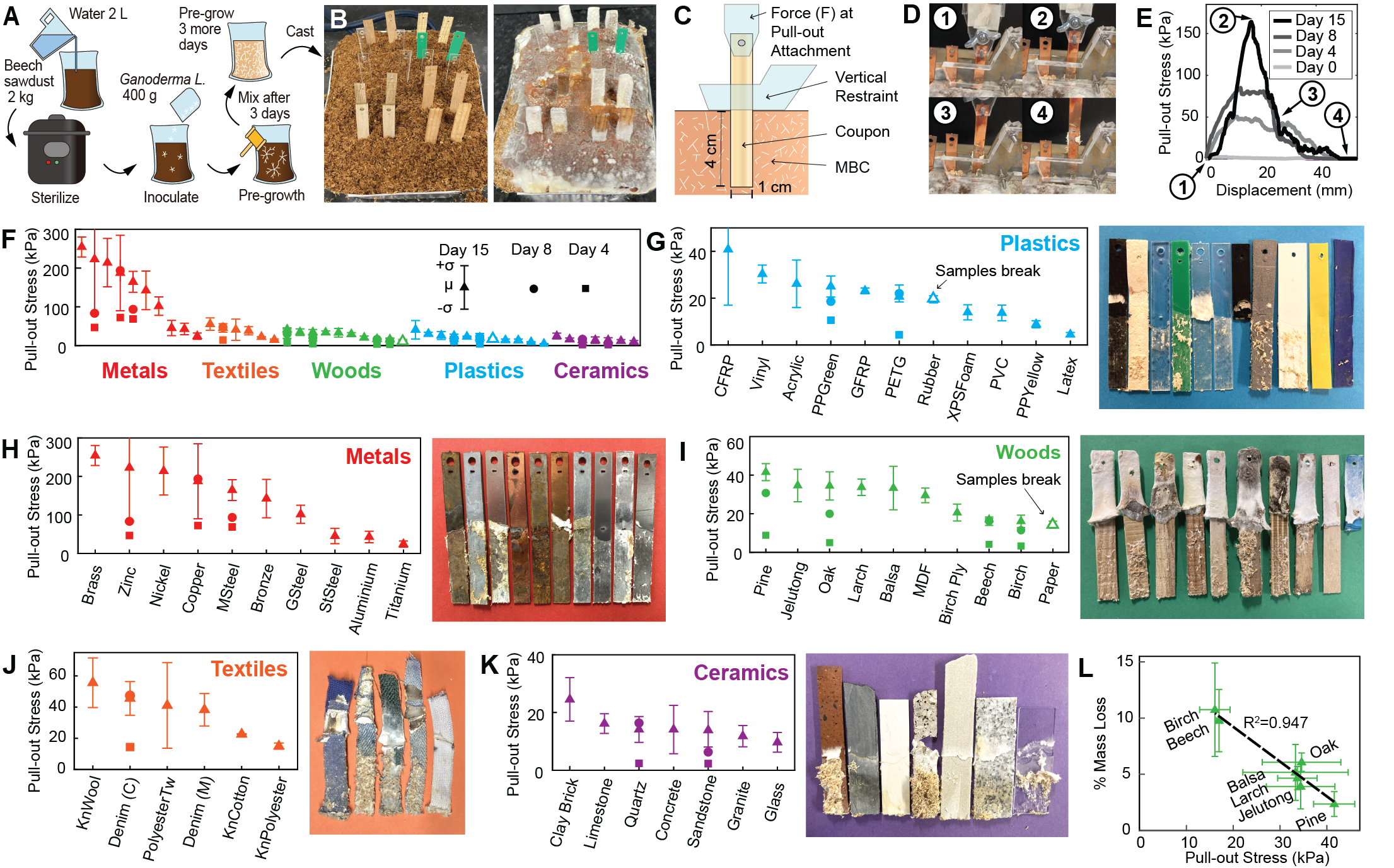}}

\caption{\textbf{Bonding of mycelium with different material coupons.} \textbf{A} Preparation sequence for a mycelium-bound composite (MBC). \textbf{B} Images of a mold with MBC and embedded coupons at the casting stage and after 15 days of growth. \textbf{C} Schematic of a coupon pull-out test where the MBC is held in place with an adjustable vertical restraint. \textbf{D} Images showing pull-out test of a copper coupon after 15 days of mycelium growth. \textbf{E} Representative stress-displacement data for zinc coupon tests at 0, 4, 8, and 15 days of mycelium growth. \textbf{F} Peak pull-out stress for all 44 materials tested. The data is organized by material group based on the average peak pull-out stress for the entire group. Individual plots show the peak pull-out stress for \textbf{G} Plastics, \textbf{H} Metals, \textbf{I} Woods and wood-based materials, \textbf{J} Textiles, and \textbf{K} Ceramics. The mean and standard deviations for at least four separate tests at 15 days of growth are shown. The mean peak pull-out stresses at 4 and 8 days of growth are shown for selected materials. \textbf{L} Mass loss versus pull-out stress for solid wood materials. }\label{fig1}
\end{figure}

We explore the direct and unaltered bond strength of mycelium within an MBC matrix. A loose sawdust substrate inoculated with a white-rot fungus (\textit{Ganoderma lucidum}) is cast directly with thin material coupons, allowed to grow, and dried at a moderate temperature of $50^\circ$C (see Methods) (Fig. \ref{fig1}A, Fig. S.1). Without heat or pressure, the bond must arise from hyphae filling voids in the MBC, mechanical interlocking at the coupon surface, and hydrogen bonding from enzymatic degradation products.

We perform pull-out tests and compute a resultant normalized \textit{pull-out shear stress}, \begin{equation}
\tau_c=\frac{F}{A_c},
\end{equation}
\noindent where $F$ is the applied vertical pull-out force, and $A_c$ the total surface area of the coupon embedded within the MBC (Fig. \ref{fig1}C-D, Methods, Fig. S.2). The tests for select materials are conducted when samples are dried after 0, 4, 8, and 15 days of mycelium growth with the coupon (see Fig. S.3). The pull-out stress before growth of the mycelium (0 days) is negligible and can be attributed to friction between the coupons and sawdust.  After four days of growth there is a substantial increase in pull-out stresses, which further increases with more growth. Preliminary tests showed little additional strengthening beyond 15 days. Growth also increases the residual friction force after debonding (Fig. \ref{fig1}E \textcircled{2} to \textcircled{4}), as the coupon is then withdrawn from a solid block rather than a loose granular medium, with MBC aggregate adhered to its surface. The pull-out stress versus displacement curves can vary between individual tests, and the type of material coupon tested (Fig. S.4).

We test the bond strength with a variety of materials, including 10 metals, 6 woven and knitted textiles, 10 wood and cellulose-based materials, 11 polymers and polymer composites, and 7 ceramic and mineral materials (see Table S.1 for processing and material details). We record the peak pull-out stress from at least four separate tests and present the average and standard deviation for all 44 materials (Fig. \ref{fig1}F), as well as for each material group (Fig. \ref{fig1}G-K). First, mycelium is indiscriminate with respect to different materials and can bond with all 44 different coupons tested. After 15 days of growth, pull-out stresses are generally above 10~kPa for all materials tested, compared to around 0.5~kPa when no growth occurs. Second, as shown in Fig. \ref{fig1}F there is an unusually high bond strength (100-260~kPa) with pure metal coupons of Cu, Zn, and Ni, as well as alloy coupons of Brass (Cu + Zn), Bronze (Cu + Sn), \textit{mild steel} (Fe + low C content), and galvanized steel (Fe + low C content + Zn coating). This high bond strength occurs because the metal ions stimulate dense mycelium growth, which is explored further in subsequent sections. Stainless steel and titanium, which do not provide ion release, do not have enhanced bond strengths. Third, porous coupons including textiles and fired brick tend to have higher bond strength, with hyphae penetrating the coupon and growing more densely at the interface (Fig. S.5), plausibly because porosity improves gas exchange and O\textsubscript{2}/CO\textsubscript{2} concentrations influence mycelium growth \cite{soh_woodpile_2023, schoder_effects_2024}.   

We find that bonding with organic wood coupons is not substantially stronger than with inorganic materials, indicating that enzymatic degradation of the coupon is not a prerequisite for effective bonding. Mass loss for selected wood coupon materials (see Supplementary Information S.1 for details) is presented in Fig. \ref{fig1}L, where birch and beech wood coupons lose a larger portion of their mass (10-15\%), but achieve a weaker bond strength. In addition to \textit{Ganoderma lucidum}, we also study the bond strength with MBCs made from \textit{Trametes versicolor}, another commonly used white-rot mycelium. While mycelium growth is less dense and bond strengths are weaker, the general findings are consistent, with universal bonding across all tested materials, and substantially higher bond strength with zinc and copper coupons (Fig. S.6).  

\subsection*{Mechanics of mycelium bonding}\label{subsec2.2}
\begin{figure}[h]
\centering
\includegraphics[width=0.9\textwidth]{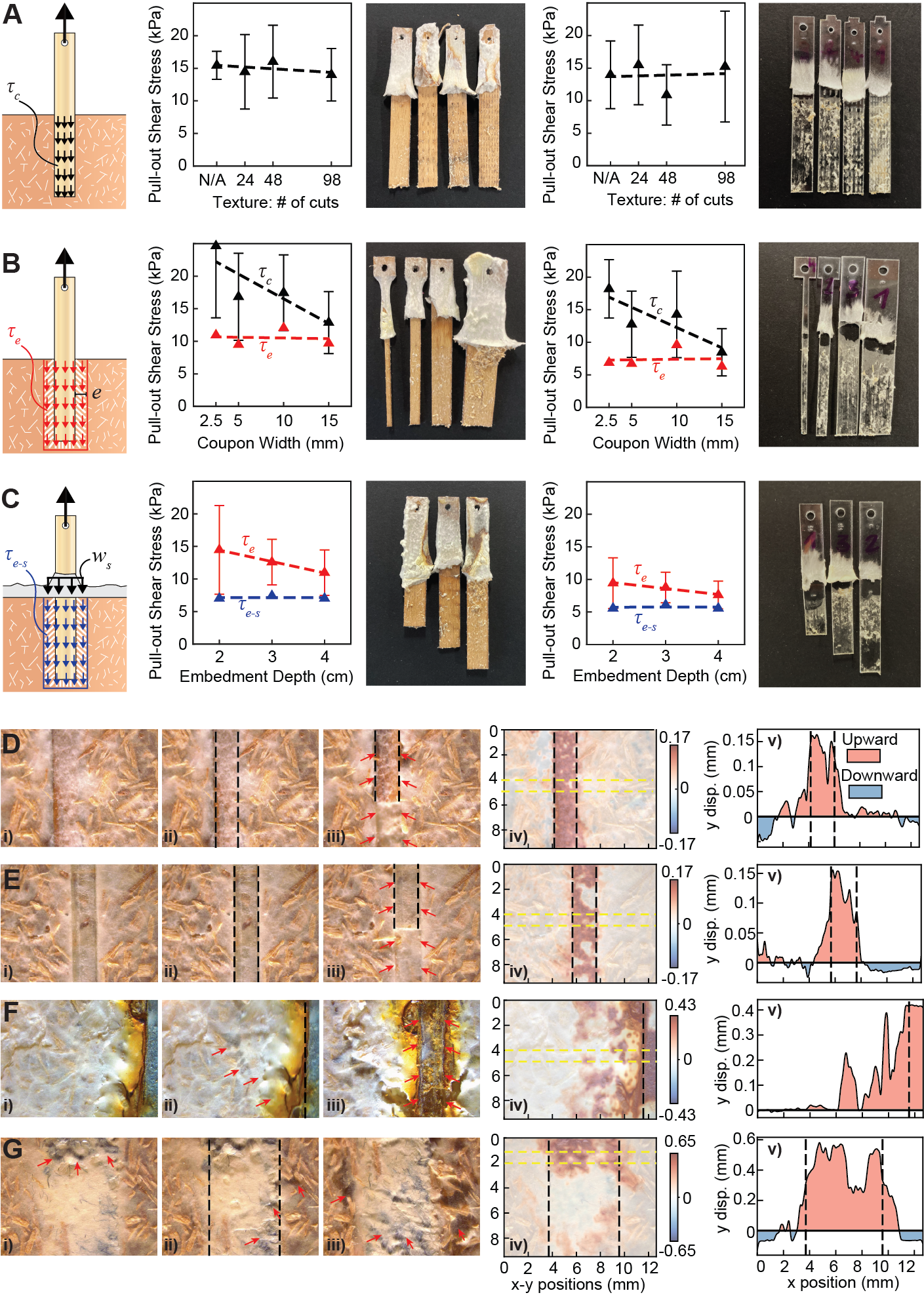}
\caption{\textbf{The bonding mechanics of mycelium.} Pull-out tests explore the influence of \textbf{A} mesoscopic texture, \textbf{B} coupon width, and \textbf{C} embedment depth. Pull-out schematic, stresses, and images of beech and PETG coupons after tests. Visual investigation of coupon pull-out is shown for \textbf{D} beech, \textbf{E} PETG, \textbf{F} zinc, and \textbf{G} denim textile (see corresponding Supplementary Video S.1). Images \textbf{i)} through \textbf{iii)} show progressive pull-out where at step \textbf{iii)} the coupons are largely debonded from the MBC with accumulated damage indicated by the red arrows. Image \textbf{iv)} is a color-shaded overlay of the vertical displacement between images i) and ii), and image \textbf{v)} is a horizontal profile of the mean vertical (y) displacement averaged over a 1~mm band of the substrate. Dark dashed lines indicate the edges of the coupons. }\label{fig2}
\end{figure}

To better understand the underlying bonding mechanics between solid inclusions and mycelium within MBCs, we vary the mesoscopic texture, width, and embedment depth of coupons made from beech wood and PETG (Polyethylene Terephthalate Glycol) plastic (Fig. \ref{fig2}A-C). Coupons with $1.5 \times 0.3 \text{ mm}$ cuts in the embedded region showed the mesoscopic texture has little influence on the pull-out strength, indicating that mesoscale space-filling and entanglement between the coupon cuts and mycelium hyphae (diameters $\approx 1.5-7\,\upmu\text{m}$) are not significant for the bonding. Microscale surface texture and macroscale substrate interactions are unaffected by the cuts and may still matter. 

When varying the width of the coupons from 2.5 to 15~mm, we observe an inverse relationship with pull-out stress for both beech and PETG, indicating that smaller solid inclusions develop a stronger relative bond with the MBC. This inverse trend occurs because the coupon-to-mycelium bonds and the corresponding stresses extend beyond the explicit coupon surface. Sequential pull-out of coupons in Fig. \ref{fig2}D and E, and Supplementary Video S.1, show deformations in the region directly next to the coupon when vertical forces are applied. Here, hyphae that connect the coupon and nearby sawdust particles are deformed and need to break before the peak pull-out force is achieved. We compute an extended shear pull-out stress as 
\begin{equation}
\tau_e=\frac{F}{A_e},
\end{equation}
\noindent where the extended coupon engagement area, $A_e$, is obtained by adding an extension of $e$ outward from each surface dimension of the coupon. This extended shear pull-out stress remains constant as we vary the coupon width. We use $e=1.1$~mm for both the beech and PETG coupons, indicating that this extended bonding phenomenon is related to the properties of the MBC (e.g., substrate particle size, particle spacing/packaging, mycelium density) rather than to individual coupon materials. The extension of $e=1.1$~mm corresponds well with our visual observations of the coupon pull-out where a region of roughly $1$~mm adjacent to the coupon edge experiences enhanced vertical deformation compared to material farther away (Fig. \ref{fig2}D and E, and Supplementary Video S.1).

When varying the coupon embedment depth, there is again an inverse trend with the pull-out stress, even after adjusting for the extended contact area ($\tau_e$). In this scenario, the \textit{mycelium skin} or external mushroom felt layer contributes more bonding strength than mycelium within the MBC. Skin thickness and density are known to influence MBC mechanical behavior and water resistance \cite{appels_fabrication_2019, sun_functionality_2020}. We further adjust the pull-out stress by subtracting a linearly distributed force, representing the mycelium skin, from the total force of the coupons as:
\begin{equation}
\tau_{e-s}=\frac{F-w_s \cdot s_{len}}{A_e},
\end{equation}
where $w_s$ is the distributed linear force, which is applied along the extended perimeter of the coupon $s_{len}=2(b_e+t_e)$, where $b_e$ and $t_e$ are the extended coupon width and thickness, respectively. We use $w_s=168\text{ N/m}$ for the beech, and $w_s=87\text{ N/m}$ for the PETG coupons, to achieve constant adjusted stresses. The higher value for beech reflects the larger skin that grows above the MBC, likely due to water and nutrient availability on  the wood coupon (Fig. \ref{fig2}C). 

While the MBC bonding mechanisms are similar for the beech and PETG coupons, these mechanisms differ substantially for other materials. Figure \ref{fig2}F parts i) and ii) show the progressive loading of a zinc coupon, and part iii) shows the MBC after the coupon is debonded and pulled out. Because the metal ions stimulate dense mycelium growth near the coupon, a larger portion of the MBC is engaged and deforms with the pulled coupon ($e\approx 5\text{ mm}$ from Fig. \ref{fig2}F iv) and v), and Supplementary Video S.1). While initial damage in this scenario resembles cone pull-out with angled cracking in the MBC, the ultimate failure occurs at the interface with the coupon because the top is restrained to ensure a shear failure (see Supplementary Information S.2). For the flexible denim coupon (Fig. \ref{fig2}G), whose initial modulus is below that of the MBC ($E_{MBC}\approx 1.6\text{ MPa}$), deformation concentrates near the applied load and damage propagates sequentially downward, as in flexible fiber-reinforced composites. Thus, the true local bond capacity is likely well above $\tau_c$.

For all four non-metallic groups, the pull-out stresses fall in a band of roughly 10–50 kPa, even though the surfaces range from waxy plastics and textiles to glass, and fired clay. If surface chemistry sets the bond strength, we would expect more spread than this. In the visual assessment of beech and PETG pull-out, deformation and damage appear in the MBC, within 1~mm from the coupon rather than just on the interface, matching the fitted $e =$ 1.1~mm (Fig. \ref{fig2}D-E). Stresses also fall as coupons are made wider and embedded deeper, indicating non-linear stress relations within the MBCs. The values in Fig. \ref{fig1} are therefore lower bounds, set by the strength of the MBC rather than by the interface. Metals are the exception and offer an opportunity where the enhanced growth around the interface increases bond capacities well beyond this range.

\subsection*{Influence of metal additives on mycelium growth and MBC bond strength}\label{subsec2.3}
\begin{figure}[h]
\centering
\makebox[\textwidth]{\includegraphics[width=1.525\textwidth]{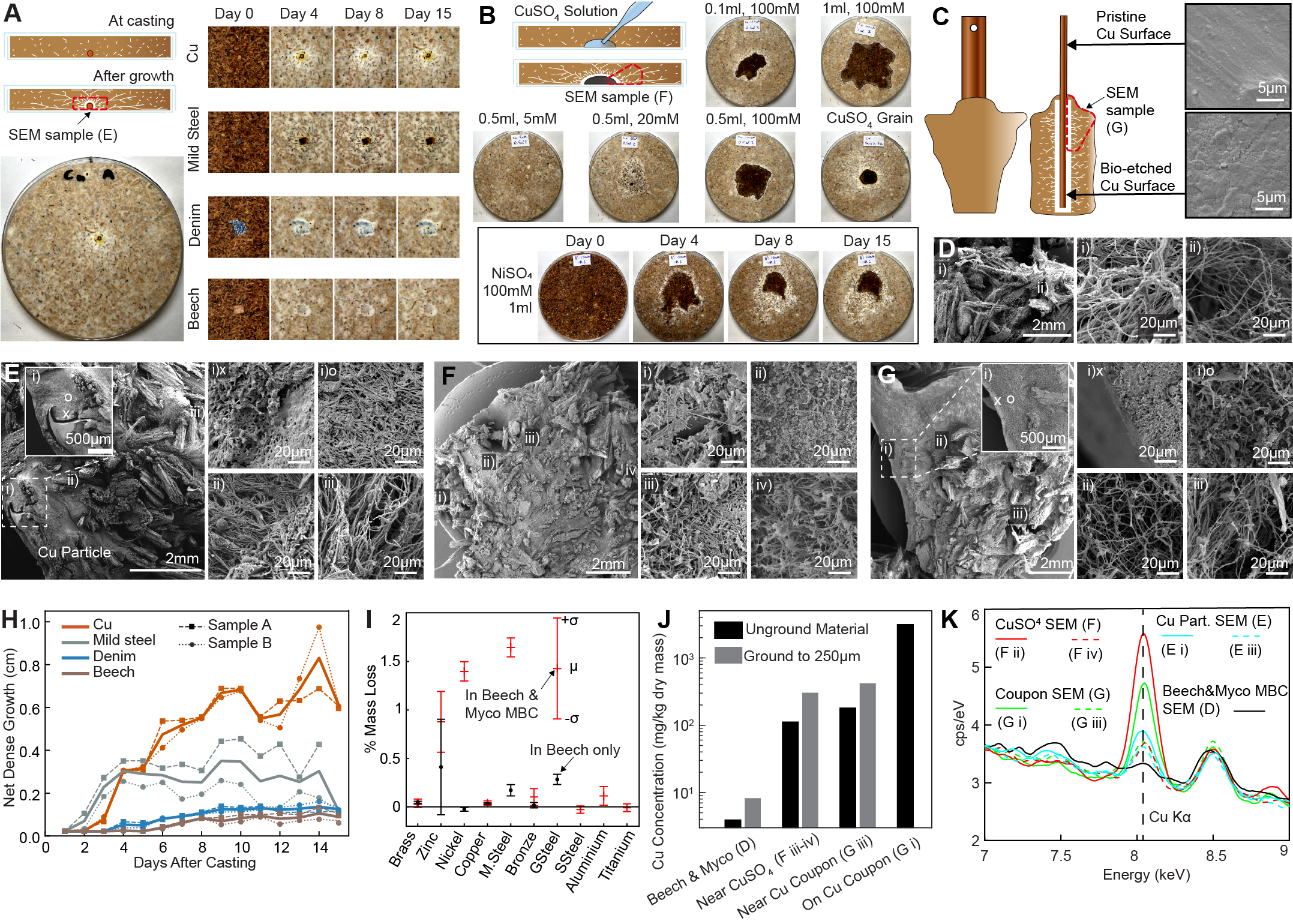}}
\caption{\textbf{Enhanced growth of mycelium with metal additions}. \textbf{A} Petri dishes cast with pre-grown MBC and particles from different coupon materials. Copper and mild steel stimulate rapid and dense growth radiating from the metal particles. \textbf{B} Petri dishes cast with pre-grown MBC and dosed with different concentrations of salt solutions. The concentration and volume affect growth. \textbf{C} Schematic of an embedded coupon and SEM images showing the copper surface after 15 days of bio-etching in an MBC. SEM images of MBCs: \textbf{D} with beech sawdust only, \textbf{E} with a copper particle, \textbf{F} around a high concentration, 0.1~mL 100~mM of CuSO\textsubscript{4}, and \textbf{G} grown next to a metal coupon.  \textbf{H} Average radius of dense mycelium growth around the four particles shown in part A. \textbf{I} Mass loss of metal coupons in an MBC. \textbf{J} ICP-OES analysis and \textbf{K} SEM elemental analysis showing copper concentrations in the MBC near different additions.}\label{fig3}
\end{figure}

To better understand the atypically high bond strength with metals, we explore mycelium growth near small particle inclusions ($\sim 1$~mm$^3$) and when the MBC is dosed with metals in salt solution (Fig. \ref{fig3}). Additions are placed at the bottom of petri dishes filled with pre-grown MBC and imaged daily to measure radial growth (see Supplementary Information S.3 and Figs. S.7-S.9). 

We observe dense mycelium growth radiating from copper and steel particles, with the growth rate being notably higher in the first days after placement (Fig. \ref{fig3}A,H). Wood, textile, and other inclusions do not produce notable radiating growth (see Figs. S.7-S.9  for more materials).  Dosing with copper (II) sulfate (CuSO\textsubscript{4}) at a 20~mM concentration results in a region of uniform enhanced growth, indicating that dissolved metal ions stimulate the mycelium (Fig. \ref{fig3}B). At lower concentrations there is no enhancement of growth while at higher concentrations the center of the dosed region has no mycelium surrounded by a ring of dense growth. Denser and more pronounced growth occurs when dosing with a high concentration but lower volume (0.1~mL vs 1~mL) or if a solid salt grain is placed in the petri dish (Fig. \ref{fig3}B). Dosing with FeSO\textsubscript{4}, NiSO\textsubscript{4}, and ZnCl\textsubscript{2} leads to similar trends (see Fig. S.10-S.11), and in specific instances (e.g. 1~mL, 100~mM, NiSO\textsubscript{4}, Fig. \ref{fig3}B), we observe that regions where mycelium is initially absent can be progressively colonized, likely as metal ions are absorbed and diffused by the mycelium. Notably, these four salts all form dications in solution and may have a distinct role in the physiological growth of the mycelium. In our tests, the toxic concentration of copper ions ($\sim$ 20 - 50~mM) is substantially higher than observed in related work on mycelium grown on agar ($\sim$ 3-5~mM) \cite{guillen_copper_2008}, because ions in the MBC would also be adsorbed by the sawdust substrate (see Figs. S.10 and S.11 for dead regions from different dosings). 

Scanning Electron Microscopy (SEM) images of a copper surface before and after mycelium growth indicate that bio-etching occurs where metal ions are released from the coupon. While overall mass loss is minimal for copper, brass, titanium, and stainless steel, the mass loss for zinc, nickel, and other metals is substantially higher when these coupons are in a growing MBC versus in a beech sawdust control (Fig. \ref{fig3}I). Aluminum, while experiencing mass loss, does not stimulate enhanced growth or increased bonding strength, possibly because it does not commonly form dications. The bio-etching is facilitated by the increased acidity from the mycelium growth (pH 3.9 of the MBC versus pH 5.5 of the plain sawdust), and by proton- and organic acid-mediated dissolution of the metal surface, consistent with mechanisms reported for fungal biocorrosion \cite{zhao_biocorrosion_2020, jarosz_organic_2006}. Copper and brass show minimal gravimetric loss, yet among the strongest bonds; as the results below show, dissolution well below the resolution of a mass balance is sufficient to enhance growth.

SEM images in Fig. \ref{fig3} E-G show the mycelium growth near a copper inclusion, around a high concentration of CuSO\textsubscript{4}, and near a solid coupon. Directly next to the additions, there is a thin region ($\sim 100\,\upmu\text{m}$) of highly densified organic growth potentially mixed with mineralized deposits (e.g. Fig. \ref{fig3}G, i)x). Next, there is a $\sim 1-2$~mm region of a high-density mycelium matrix (e.g. Fig. \ref{fig3}E, i)o), and further from the additions ($\sim 1$~cm), the density becomes similar to an MBC with only sawdust (Fig. \ref{fig3} D). More SEM images and details are provided in Supplementary Information S.4 and Figs. S.12-S.19.

The increased growth appears to be associated with the physiological needs of the mycelium, where the sawdust substrate alone does not have sufficient metal ions such as copper and zinc that are well known to be needed for biological functions \cite{robinson_fungal_metal_2021} — a deficiency confirmed by our Inductively Coupled Plasma Optical Emission Spectroscopy (ICP-OES) and SEM elemental analyses (Fig. \ref{fig3}J, and Fig. S.20). The ICP-OES analyses show that the mycelium absorbs Cu ions because samples that are partly ground and sieved to $\leq 250\,\upmu\text{m}$ show higher concentrations of Cu than base materials that are not pre-ground (Fig. \ref{fig3}J). We assume the mycelium constitutes a larger portion of the finer ground fraction because it has lower mechanical strength than the beech fibers and therefore fragments more readily during grinding. The ICP-OES analyses and SEM elemental analyses both show that the mycelium absorbs and transports Cu ions through its network (Fig. \ref{fig3}J-K). The thin layer of growth on the solid copper coupon had a high copper concentration of 3150 mg/kg (unground sample). MBC sampled farther, but still near the coupon, contains 180/420 mg/kg copper (unground/ground samples), and MBC near the CuSO\textsubscript{4} dose contains 111/303 mg/kg (unground/ground). These readings are against 3.9/8.2 mg/kg in the base MBC (unground/ground), indicating an enrichment roughly 28 to 51 times the concentration of the base MBC. Since the mycelium is the only continuous phase linking these regions, this gradient indicates transport of copper through the hyphal network rather than diffusion from the inclusion alone.

\begin{figure}[h]
\centering
\makebox[\textwidth]{\includegraphics[width=0.742\textwidth]{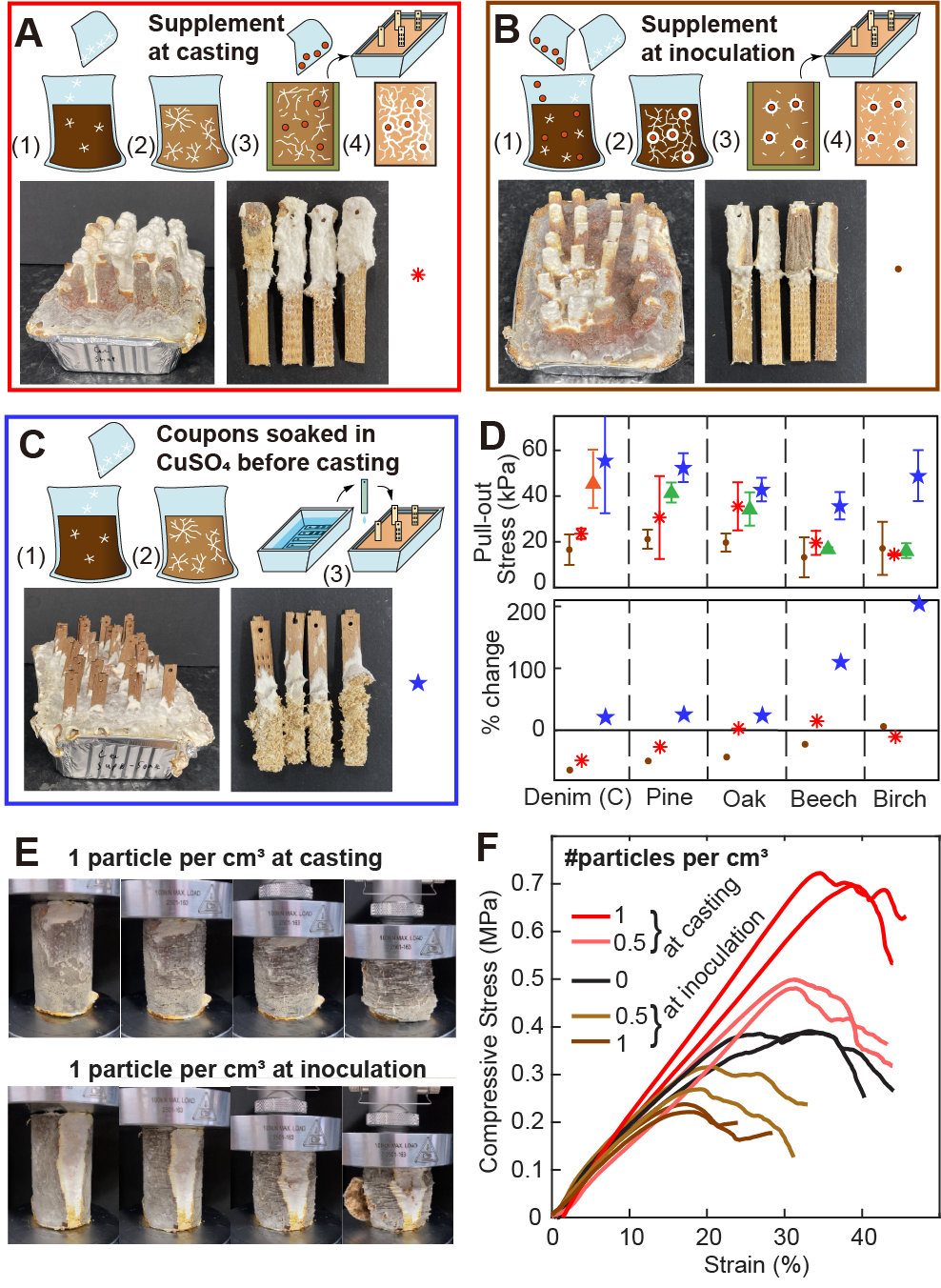}}
\caption{\textbf{Mycelium bond strength with Cu additions.} Conceptual and observed MBC growth when:  \textbf{A} Cu shot particles are added at casting, \textbf{B} Cu shot particles are added at inoculation, and \textbf{C} Coupons are pre-soaked in a 50~mM CuSO\textsubscript{4} solution prior to casting. \textbf{D} Pull-out stress for coupons with original and Cu supplemented growth conditions. The percentage change for the Cu supplemented growth compared to the original growth conditions is shown below. Triangular markers show the original pull-out stresses, and markers for the supplemented cases are shown with the previous subfigures. Images \textbf{E}, and results \textbf{F} of compressive cylinder tests for MBCs with Cu shot particles added at casting and at inoculation.
}\label{fig4}
\end{figure}

Figure \ref{fig4} explores the MBC bond strength with copper additions. So that the water content of the MBC remains constant, we add \textit{copper shot} particles at an approximate concentration of one particle per cubic centimeter of MBC, and also test coupons soaked in 50~mM CuSO\textsubscript{4} solution (Supplementary Information S.5 and Fig. S.21-22). Coupon pull-out stresses for MBCs with copper shot supplement are typically lower than for the base MBC with no Cu addition, while coupons soaked in CuSO\textsubscript{4} have a higher pull-out stress (Fig. \ref{fig4} D). These soaked coupons also lead to different mycelium growth characteristics, with dense mycelium growth occurring where the soaked coupon is in contact with the substrate, but with no mycelium growth above the MBC (Fig. \ref{fig4} C). In the base case with no additives, and in cases supplemented with copper shot, there is mycelium growth on the coupon above the MBC, but no enhanced growth at the coupon-MBC interface (Fig. \ref{fig4} A,B). 

Figure \ref{fig4} F shows that copper shot supplemented during the initial mycelium inoculation reduces the MBC ultimate strength, while supplementing at the later casting stage increases the strength. The lower strength with initial supplementation is due to the MBC being broken apart, mixed, and recast into a mold. After the strong clumps of mycelium around copper particles are broken down, they do not regrow after casting because the rate of stimulated growth has slowed (Fig. \ref{fig3} H). In contrast, copper stimulated clumps of mycelium that grow after casting strengthen the local material, and interconnect into an overall stronger matrix (conceptual growth in Fig. \ref{fig4} A). Localized mycelium growth directly around copper shot particles also explains why these additions do not increase pull-out strength for coupons, which would be mechanically independent from the densely grown mycelium clumps. In contrast, when copper is only available from the coupons soaked in CuSO\textsubscript{4}, the stimulated growth occurs on the coupons and increases the pull-out stresses. These results suggest that the scarcity of metal ions in the substrate can be used to enhance and tailor dense growth by localized supplementation.

\subsection*{Harnessing mycelium bonding for bio-hybrid composites}\label{subsec2.4}
We demonstrate three bio-hybrid composites that exploit mycelium bonding for stiffness, strength, and function. First, we test two 2.4 meter long beams with a width of 20~cm and a depth of 40~cm to explore if reinforced bio-hybrids can serve as load-bearing structural systems (Fig. \ref{fig5}A). The beams are fabricated by casting 75 kg of pre-grown MBC into pre-fabricated molds (see Supplementary Information S.6, Fig. S.23, and \cite{scott_bioknit_beams_2026} for details on the beams). One beam is reinforced with a total of six 2.4 meter long strips of pine wood (2~cm wide and 2~mm thick), where three strips are placed near the bottom of the beam and three are placed near the top, thus providing both tensile and compressive reinforcement. After two weeks of growth and one month of air drying, the beams reach final masses of 40.7 kg for the unreinforced and 39.5~kg for the reinforced (attributed to variation in fabrication and water content). The beams are tested in a 3-point bending configuration (Fig. \ref{fig5}A, Fig. S.23). The reinforced beam has a higher ultimate capacity than the unreinforced  (2.5~kN versus 0.43~kN) and a higher stiffness (45~kN/m versus 15~kN/m), representing approximately a sixfold increase in strength and a threefold increase in stiffness. These results do not account for the self-weight and small loading blocks used in testing which together would equate to $\sim0.26$~kN (Supplementary Information S.6). The unreinforced beam fails in a brittle manner from a single midspan tensile crack. In the reinforced beam, midspan cracking is arrested by the tensile reinforcement and transitions to $45^{\circ}$ shear cracking, giving residual capacity after the peak load and indicating that shear reinforcement is the next requirement for these structures.

Next, we test three scaled \textit{panel} components that are 20 cm long, 15 cm wide, and 3 cm thick  (Fig. \ref{fig5}B). These components include: 1) a monolithic un-faced MBC panel, 2) a sandwich panel with birch veneers on the top and bottom, 3) a sandwich panel with a PETG veneer on top and a birch wood veneer on the bottom. The sandwich panels have ultimate capacities of 156~N for the birch veneer reinforced, and 176~N for the birch and PETG reinforced, roughly 2.3 and 2.6 times that of the un-faced system (69~N). The stiffness is also increased to 18.1~N/mm and 21.7~kN/m with the addition of veneers compared to 6.2~kN/m for the base MBC system. As with internal reinforcement, veneers provide stiffness, improved strength, ductility, and residual capacity. The un-faced panel fails in the midspan, while the sandwich panels fail with $45^{\circ}$ shear cracks near the supports and with subsequent debonding between the veneer and MBC. These sandwich systems demonstrate that external veneer facings can improve strength and stiffness while also allowing for a desired surface cover of the MBC. 

Finally, we test a \textit{window} system to demonstrate that the mycelium bond can resist water permeation, thereby serving functional, non-structural purposes (Fig. \ref{fig5}C). We use a specialized mold to cast an MBC frame around a clear PETG pane, forming a window with an 11 cm-wide opening (see Supplementary Information S.6, Figs. S.24 and S.25 for details).  When laid on its side, the window frame extends 3 cm above the PETG pane, creating a cavity that we fill with approximately 190~mL of water and monitor for leaks over 37 days (concluded because contamination was discovered on day 34). The frame absorbs 40~mL of water in the first 24 hours, another 22~mL in the subsequent 48 hours, and 25~mL in the remaining 34 days. We see capillary action dragging water up along the exterior of the mycelium and over the top surface of the frame starting on the third day of testing, and we first observe moisture on the outside of the frame on day 15 of testing (Fig. S.25). The bottom surface of the window and the bottom of the frame remain dry for all 37 days of testing. Subsequent dissection of the specimen shows that the external moisture primarily occurs due to water traveling along the external surface and the external layers of the MBC rather than along the region where the PETG and MBC are bonded. Future work on strengthening the external skin layer and hydrophobicity of MBCs can further make bonded multifunctional composites that are near-to or fully impermeable.

\subsection*{Discussion}\label{subsec2.5}
 We introduce a methodology for testing the unaltered bond strength of coupons that are pulled vertically from a mycelium-bound composite (MBC) grown naturally without applied heat or external modification. Tests of 44 different materials all show that growth of the mycelium forms an effective bond that is much stronger than simple frictional interactions between the sawdust substrate and embedded coupons. While unaltered bond strengths reported here (10-50~kPa for most materials) are substantially lower than hot-pressed mycelium-wood systems (1–2~MPa \cite{sun_functionality_2020, cheng_investigation_2025, sun2025progress}), the ion-stimulated bonds with metals approach this range (100-260 kPa), purely through biological mechanisms. This result suggests that combining ion supplementation with thermal processing could yield interfacial bond strengths that rival or exceed conventional adhesives. Mechanistic exploration suggested that the mushroom skin and the engagement region around inclusions are important factors in the bond strength and can be engineered to improve performance; for instance, reinforcing bio-hybrids with multiple smaller inclusions may create stronger and more efficient designs.

The higher bond strength with metal coupons made from copper, zinc, nickel, brass, bronze, mild steel, and galvanized steel arises from three linked mechanistic effects: a thin layer of highly densified mycelium growth directly on the coupon, a several-millimeter engagement zone in place of the 1~mm typical of the base material, and strengthening of the surrounding MBC that prevents failure adjacent to the bond. High concentrations of metal ions are known to be detrimental to mycelium growth and are often used in commercial fungicides \cite{robinson_fungal_metal_2021}, however, metal ions are also well known to be essential for physiological processes, which explains the enhanced growth. The base substrate, including the tap water used to hydrate it, contains only 8.2 mg/kg copper (Fig. \ref{fig3}J), more than an order of magnitude below the concentrations we measure in MBC adjacent to metal inclusions; thus indicating transport by the mycelium away from solid inclusions when they are present. Because all growth-enhancing metals in our study form dications in solution, future work should systematically investigate how cation valency, specific ion combinations, and optimal concentrations influence mycelium growth in MBCs. Our preliminary findings in Fig. \ref{fig3} and the Supplementary Information indicate that low doses but high concentrations of ions stimulate more concentrated and denser growth. These growth patterns correspond to adaptive foraging strategies for fungal mycelium, which can switch between dense \textit{phalanx-type growth} in nutrient-rich zones and sparse exploratory \textit{guerrilla growth} in nutrient-deficient environments \cite{ye2006trade, aleklett2021fungal}. Furthermore, a localized nutrient source in an otherwise nutrient-deficient environment can promote localized colonization that supplies the broader network, as we observed around metal inclusions and the ion transport demonstrated by our ICP-OES and SEM elemental analysis.

Using coupons soaked in an ion solution, we show that this enhanced growth from ion supplementation could be harnessed to improve localized bonding with MBCs. Ion supplementation could be used to grade material properties, to selectively enhance growth within the MBC \cite{teoh2024manipulating}, or to alter permeability and hydrophobicity through greater hyphal density. Timing matters as well as location, where supplementing early was detrimental, while supplementing at final casting increased strength. Such late-stage ion supplementation has strong potential to improve mycelium manufacturing processes that depend on interfacial bonding such as biowelding \cite{raslan_biowelding_2025, bai_biowelding_2026}, additive manufacturing \cite{gantenbein_three-dimensional_2023}, and layering of anisotropic composites \cite{saez_enhancing_2024, rigobello_compressive_2022}. Localized ion delivery also reduces overall cost and allows for compostability at the end of life. For instance, pre-soaking would use under a milligram of copper per inclusion, whereas distributing copper shot at one particle per cubic centimeter approaches 5 wt\% of the MBC.

Building upon these findings, we demonstrate that harnessing mycelium bonding to create bio-hybrid systems can achieve meaningful structural and functional capabilities that extend well beyond what MBCs alone can offer. To our knowledge, the 2.4-meter reinforced beam is the largest monolithically grown, reinforced load-bearing mycelium element reported to date. With a sixfold increase in strength and a threefold increase in stiffness over the unreinforced system, the beam can support a person walking across it, demonstrating that load-bearing mycelium structures at architectural scales are within reach. Veneered sandwich panels and a water-retaining window extend the same principle to functional, multi-material, and sealing applications.

By demonstrating that mycelium bonds universally and that bond strength can be deliberately engineered through localized ion supplementation, this work opens new design levers for structural and functional applications. Future work should focus on optimizing ion supplementation strategies, creating holistic reinforcement approaches, improving long-term moisture and durability performance, and integrating this bonding knowledge into scaled manufacturing processes, including additive fabrication and biowelding. More broadly, as the construction and manufacturing industries face mounting pressure to decarbonize, materials that are grown rather than manufactured — and whose interfaces can now be rationally engineered — represent a compelling and timely alternative to synthetic composites.

\subsection*{Methods}\label{subsec2.6}
\subsubsection*{Mycelium-bound composite preparation}
The MBC substrate used in this work is created using 50\% tap water (2 L) from Newcastle upon Tyne, United Kingdom, mixed with 50\% beech sawdust ($2 \text{ kg}$) purchased from J. Rettenmaier \& Sons GmbH \& Co. KG, Germany (spec Räuchergold HB 500/1000 particle size 0.5~mm to 1~mm). The sawdust, molds, coupons, and other inclusions are autoclaved for at least 30 minutes at $125^\circ$C. Items that cannot be autoclaved such as the plastic coupons are disinfected by spraying with 70\% (v/v) aqueous isopropanol, then allowed to air dry prior to casting. The wet sawdust substrate ($4 \text{ kg}$ total) is inoculated with 10 wt\% (400 g) of \textit{Ganoderma lucidum} (Reishi) mushroom grain spawn (ID M9726-5LSR) purchased from Urban Farm-It (UK). The strain was not sequenced, and may be a \textit{Ganoderma lingzhi}, a common commercial reishi spawn. In Fig. S.6 we show results with \textit{Trametes versicolor} (Turkey Tail) mushroom grain spawn (ID M9911) from the same supplier. The initial inoculation and later casting of molds were conducted within an aseptic field maintained by the updraft of a Bunsen burner to minimize airborne contamination. After inoculation, the MBC is pre-grown in a dark growth chamber at $25^\circ$C.  After three days, and subsequently after three more days (6 days total) the mycelium-sawdust matrix was broken down into a fine consistency (maximum clump size $\approx 5 \text{ mm}$) to allow for even colonization of the substrate. After the second mixing stage (on day 6), the molds were filled with the loose MBC substrate, and coupons were manually inserted. Molds were loosely covered with aluminum foil to maintain the MBC moisture content and were again grown in a dark growth chamber. Molded systems such as cylinders for compressive testing were demolded after 4 days in the growth chamber and were again covered to preserve moisture. Samples were inspected occasionally to ensure no contamination and were removed from the growth chamber at the specified day. For tests on day 0, the samples were dried directly after casting. Drying was conducted in a Memmert HPP410eco Constant Climate Chamber for 72 hours at $50^\circ$C with humidity maintained at 15\%. While there was some variation depending on the mold type, samples typically lost 50\% of their water mass in the first 4-5 hours, and over 96\% of their water mass in the first 24 hours in the drying chamber. Concentrations of O\textsubscript{2} and CO\textsubscript{2} were not systematically controlled during the growth and could be explored further in follow up studies.

\subsubsection*{Coupon preparation and testing}
Coupons were cut from 44 different materials summarized in Table S.1. Typical dimensions were 8~cm long, 1~cm wide, and 1~mm thick, however dimensions do vary and are typically larger for the ceramic coupons, which would break when narrow and thin. Normalizing the pull-out force by the embedded contact area provides a reasonable comparison between coupons of different sizes. To test the influence of mesoscopic texture, beech and PETG coupons are perforated with 24, 48, and 98 cuts that are 1.5~mm long and approximately $300\,\upmu\text{m}$ wide (single laser cut). Coupons were cast at a spacing of roughly 4~cm from each other, and embedment depth was carefully measured to be 4~cm, except when varied for Fig. \ref{fig2} C. The pull-out tests were conducted with a uniaxial testing (Instron Universal 68TM-50) machine. A 1~kN load cell with a rated accuracy of $\pm$0.1~N and a resolution of 0.01~N was used; while typical pull-out forces for most materials were above 15~N, the higher capacity accommodated the substantially larger forces observed with metal coupons. The coupons were attached using a pin to ensure that a predominantly vertical force was transmitted from the frame to the coupon during pull-out. When a pin connection was not possible, such as with ceramics, the coupons were gripped by tightening two acrylic blocks around the coupon. The mold was positioned to ensure pull-out force was applied vertically. A dedicated frame with a vertical restraint shown in Fig. S.2 was used to hold the MBC and mold during the test. The vertical restraint had a gap of 8~mm allowing around 3~mm distance between the restraint and the edge of the coupons, and the gap was widened as needed for thicker coupons. The pull-out tests were conducted at a rate of 2~cm per minute, ensuring there are no dynamic effects, and because preliminary tests at half-speed did not show observable differences. We conduct at least four tests for each material presented in Fig. \ref{fig1} and at least six tests for each case presented in Fig. \ref{fig2} and Fig. \ref{fig4}D. The number of tests is limited by the time it takes to grow and test the multiple samples. While there is inherent variability in the data, key trends, such as the bonding mechanisms and ion-enhanced growth, are effectively supported by the available data.

\subsubsection*{SEM sample preparation and imaging}
Samples were cut out from mycelium samples with a sharp scalpel, aiming to preserve the integrity of the cut surface. Fixation was performed with a 2\% glutaraldehyde in Sörensen's Phosphate Buffer, 15 minute rinse and 24 hour fixation. Samples were then rinsed twice with a Phosphate Buffer, and were dehydrated with ethanol by increasing the ethanol to water content in stages 30 minutes at 25\%, 30 minutes at 50\%, 30 minutes at 75\%, and twice with 100\% ethanol for 1 hour each. Drying was completed with a Tousimis Critical Point Dryer, samples were mounted on Acheson's Silver ElectroDag discs, and were coated 15 nm of gold using a Polaron SEM coating unit. Imaging was conducted with a Tescan Vega 3LMU scanning electron microscope, fitted with a Bruker XFlash® 6 | 30 detector for Energy-dispersive X-ray spectroscopy analysis. 

\subsubsection*{Inductively coupled plasma optical emission spectroscopy (ICP-OES) analysis}
We conduct Inductively Coupled Plasma Optical Emission Spectroscopy (ICP-OES) analysis to determine the elemental concentrations in select samples. We obtain three five-gram samples of (1) a base MBC consisting of beech sawdust with grown mycelium, (2) MBC near the region dosed with 0.1~mL, 100~mM, of CuSO\textsubscript{4}, and (3) MBC near a solid copper coupon. We obtain an additional sample (4) from the thin ($\approx100\,\upmu\text{m}$)  layer of densified mineralized deposits lying directly on the metal coupon surface, though only 0.5~g could be collected from this layer. All samples are dried, broken down, and ground to pass a 1~mm sieve. From each, we reserve 0.5~g of this coarse fraction; for samples (1)-(3), the remaining material is ground further to yield a second 0.5~g portion passing a $250\,\upmu\text{m}$ sieve, the grind specified by the method. Only the coarse fraction was available for sample (4). Each 0.5~g portion is digested with 1~mL deionized water, 9~mL concentrated HNO\textsubscript{3}, and 3~mL concentrated HCl by microwave-assisted acid digestion following EPA Method 3051A \cite{epa_3051a_2007}, filtered, and made up to 50~mL with deionized water. Acid blanks are digested alongside each batch and all reported values are blank-corrected. Solutions are analyzed on an Agilent 5800 ICP-OES spectrometer, and solution concentrations are converted to dry-mass concentrations as $C_\mathrm{sample} = C_\mathrm{solution}\,V/m$, with $V = 50$~mL and $m = 0.5$~g; all copper concentrations reported here are therefore in milligrams of copper per kilogram of dry sample (mg/kg). Because EPA Method 3051A is an acid extraction rather than a total decomposition, these values represent acid-extractable copper. Each condition was measured once ($n = 1$), so the concentrations indicate relative enrichment rather than precise absolute values.

\backmatter
\bmhead{Acknowledgments}
The authors are grateful for funding support from the Simons Foundation through their Pivot Fellowship program. The authors also acknowledge partial support from the University of Michigan through the Michigan Materials Research Institute (MMRI). The paper reflects the views and opinions of the authors, and not necessarily those of the funding entities. We thank Oliver Perry and Nathan Hudson for technical lab support at the Hub for Biotechnology for the Built Environment at Newcastle University. We also acknowledge assistance from Erin Cocks and Ross Laws at the Newcastle University Electron Microscopy Research Services; Clair Roper, Newcastle University, for assistance with analytical material analysis, and Michael Finley, Newcastle University, for assistance with large-scale testing. Finally, we acknowledge Angela Sherry, Glenn Wilcox, and Timothy James for helpful discussions related to this work.

\bmhead{Author contributions}
E.F., B.B., and J.S. conceived the study and developed the methodologies. E.F. and R.K. completed the experiments. J.M.-W. designed and supervised the fungal culture assays, electron microscopy, and elemental analyses characterizing mycelium--metal interactions. V.C., K.Y., and E.F. analyzed the data and prepared the figures. E.F., V.C., and K.Y. drafted the manuscript. E.F., B.B., and J.S. acquired the funding and supervised the project.  All authors discussed the results and contributed to revising the manuscript.

\bmhead{Data availability}
All data presented in this paper is available at doi: 10.5281/zenodo.21824634. 

\bmhead{Code availability}
All codes related to data analysis presented in this paper are available at doi: 10.5281/zenodo.21824634. 

\bmhead{Competing interests}
The authors declare no competing interests.


\bibliography{sn-bibliography}

\begin{figure}[h]
\centering
\makebox[\textwidth]{\includegraphics[width=1.525\textwidth]{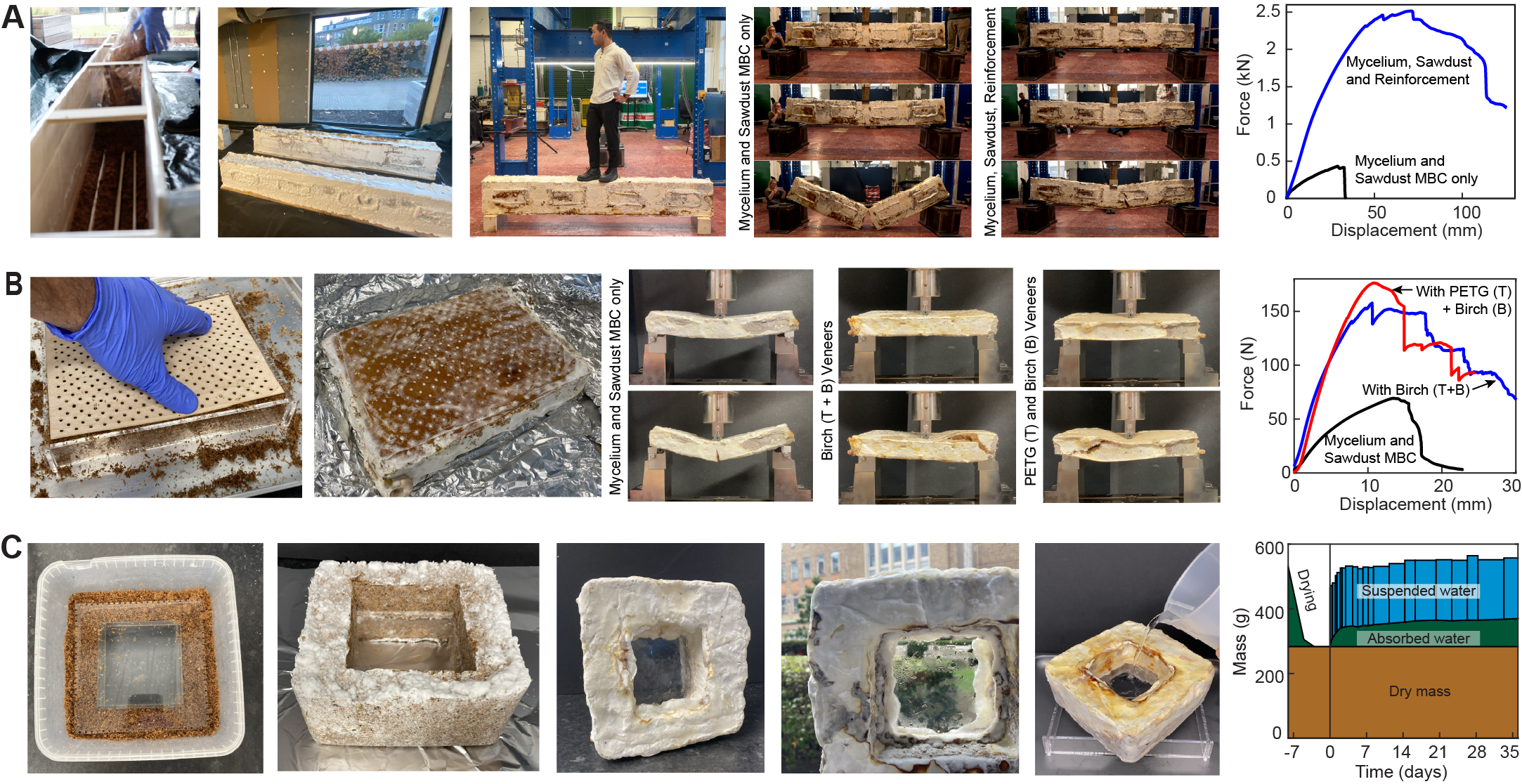}}
\caption{\textbf{Bio-hybrid systems integrating MBCs with other components.} \textbf{A} 2.4 meter long beams with and without reinforcement. The reinforced beam can support 2.5 kN, allowing a person to walk over it. \textbf{B} Panel components where MBC is sandwiched between birch and PETG veneers. The external veneers strengthen the component and change the nature of how it  fails in bending. \textbf{C} A window where a PETG sheet is embedded in an MBC frame. The water permeation of the bond is tested by suspending water in the frame for more than a month. The casting, growth, use cases, and testing results are shown for all three bio-hybrid systems. }\label{fig5}
\end{figure}

\end{document}


\title{Supplementary Information: Ion-stimulated mycelium growth enhances bond strength for bio-hybrid systems}


\author*[1,2,3]{\fnm{Evgueni} \sur{Filipov}}\email{filipov@umich.edu}

\author[1]{\fnm{Vaibhavi} \sur{Chidella}}\email{chvaibhu@umich.edu }

\author[1]{\fnm{Kwanwoo} \sur{Yi}}\email{kwyi@umich.edu }

\author[3]{\fnm{Romy} \sur{Kaiser}}\email{romy.kaiserstyle@gmail.com}

\author[4]{\fnm{Jon} \sur{Marles-Wright}}\email{jon.marles-wright1@newcastle.ac.uk }

\author[3]{\fnm{Ben} \sur{Bridgens}}\email{ben.bridgens@newcastle.ac.uk }

\author[3]{\fnm{Jane} \sur{Scott}}\email{jane.scott@newcastle.ac.uk }

\affil*[1]{\orgdiv{Department of Civil and Environmental Engineering}, \orgname{University of Michigan}, \orgaddress{\street{2350 Hayward St.}, \city{Ann Arbor}, \postcode{48109}, \state{MI}, \country{United States}}}

\affil[2]{\orgdiv{Department of Mechanical Engineering}, \orgname{University of Michigan}, \orgaddress{\street{2350 Hayward St.}, \city{Ann Arbor}, \postcode{48109}, \state{MI}, \country{United States}}}

\affil[3]{\orgdiv{School of Architecture, Planning and Landscape}, \orgname{Newcastle University}, \orgaddress{\city{Newcastle upon Tyne}, \postcode{NE1 7RU}, \country{United Kingdom}}}

\affil[4]{\orgdiv{Centre for Bacterial Cell Biology}, \orgname{Newcastle University}, \orgaddress{\city{Newcastle upon Tyne}, \postcode{NE1 7RU}, \country{United Kingdom}}}

\maketitle

\section*{S.1 Mycelium-bound composite preparation and growth}

\begin{figure}[H]
    \centering
    \makebox[\textwidth]{\includegraphics[width=1.0\textwidth]
    {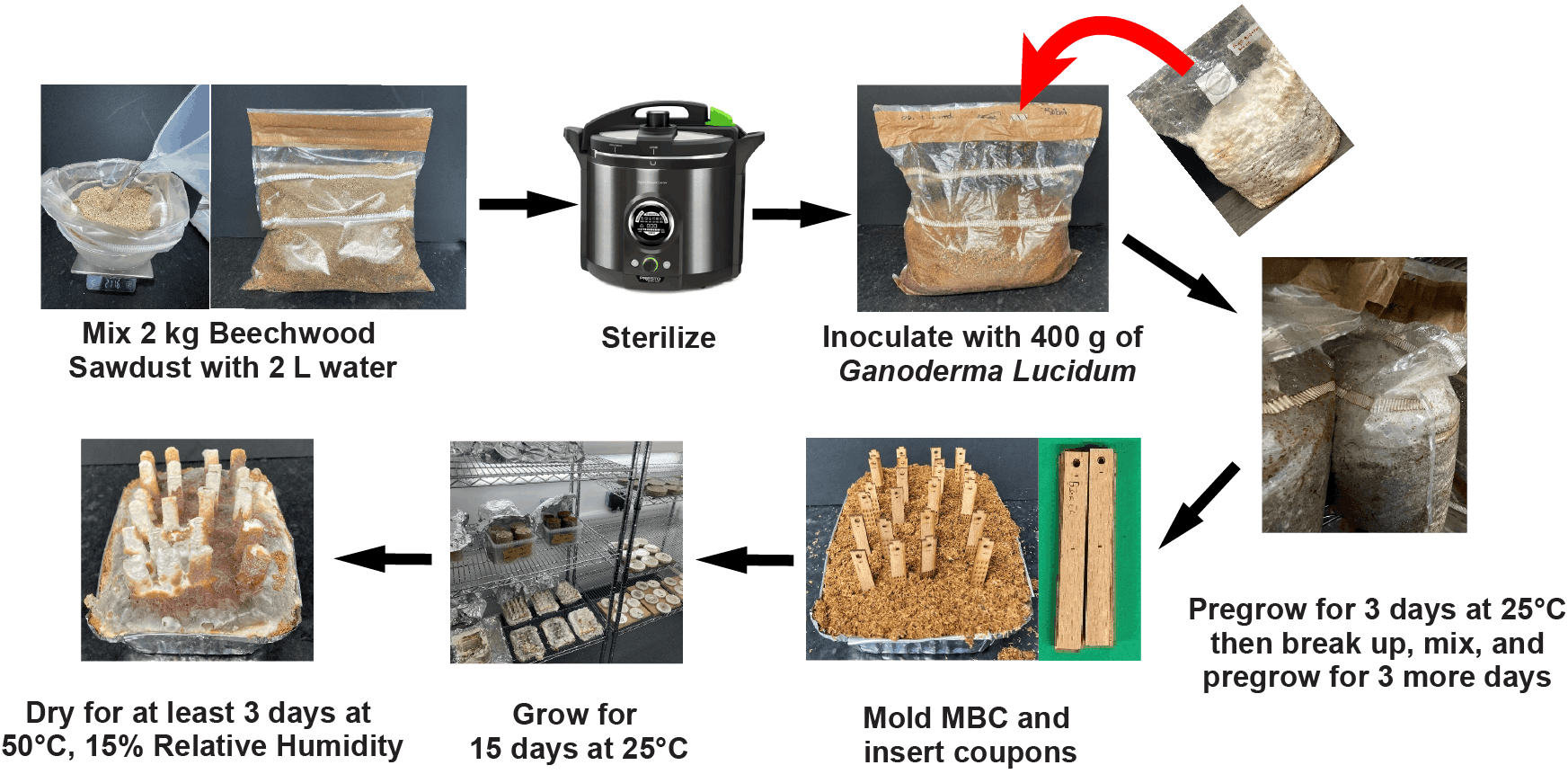}}
    \caption{{Images of the physical process of preparing, pre-growing, casting, and drying of MBCs with coupons. }\label{figS1}}
\end{figure}

The core details of the mycelium-based composite (MBC) preparation are described in the methods section, and images of the physical process are shown in Fig. \ref{figS1}. We use autoclavable bags with micro-porous filter patches that allow for air exchange. Sawdust and water are mixed and sterilized, then after the substrate is cooled to room temperature it is inoculated with commercially supplied grain spawn. Inoculation is conducted within an aseptic field maintained by the updraft of a Bunsen burner. The bags are re-sealed and allowed to grow for an additional 6 days prior to casting. At days 3 and 6 of this pre-growth stage, the MBC is broken down into a finer consistency by manually breaking clumps and shaking the bags. The bags are not opened at these stages, and are only opened under an aseptic field for the system casting. After samples are cast, they are covered with an aluminum foil to preserve water content and reduce the risk of airborne contamination. In our experiments, we observed contamination after only one casting session of over twenty separate castings. The MBC systems are dried in a constant climate chamber for 72 hours, and are tested within a week after the drying process. 

To determine mass loss for Figs. 1L and 3I, we take 2.5~cm long by 1~cm wide coupons of the different woods and metals. The wood coupons are dried for 72 hours in a constant climate chamber at $50^\circ$C with humidity maintained at 15\%. The coupons are all weighed with a Sartorius analytical balance with 0.1~mg readability, then cast fully submerged in the MBC. Coupons are spaced approximately 2~cm apart within the MBC to minimize potential cross-over effects of ion-stimulated growth. After 15 days of MBC growth, the coupons are cleaned with warm soap water and scrubbed gently with a sponge to remove mycelium and its residues. The samples are then dried and weighed. For the metal coupons, we perform a control study, where we place coupons in a wet beech sawdust substrate that is not inoculated with mycelium. The zinc, mild steel, and galvanized steel experience some mass loss in this control setup due to oxidation (Fig. 3I).

\section*{S.2 Coupon pull-out testing}
\begin{figure}[H]
    \centering
    \makebox[\textwidth]{\includegraphics[width=0.7\textwidth]
    {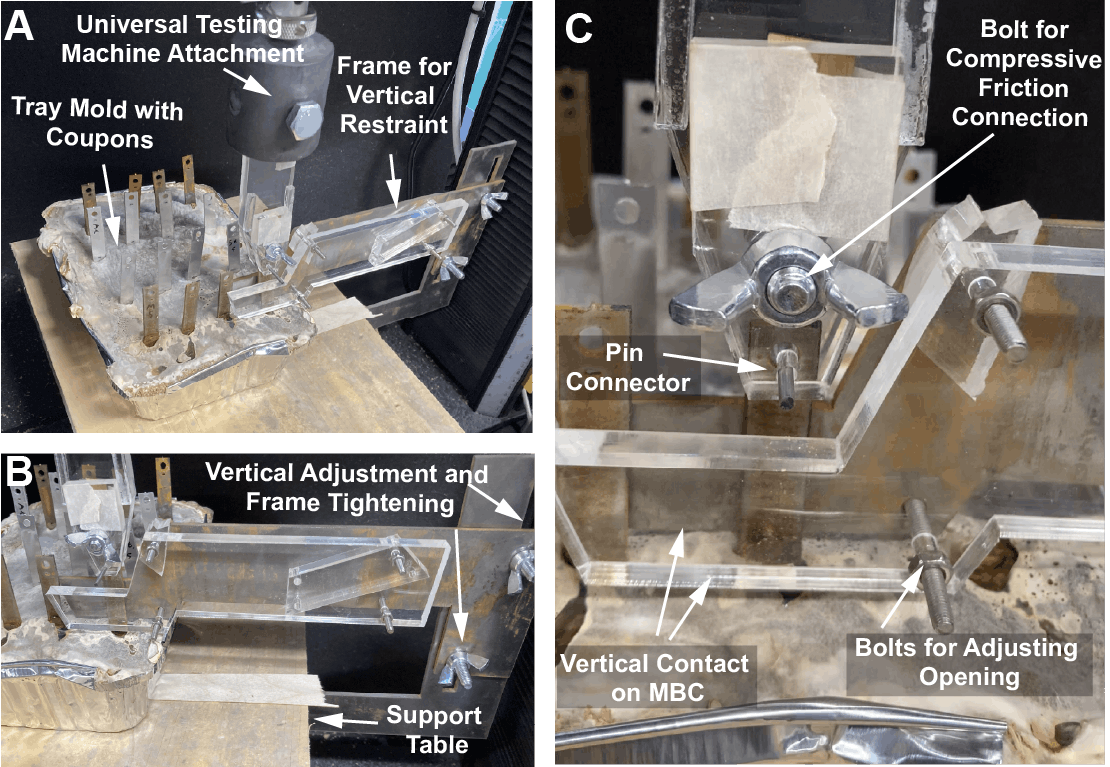}}
    \caption{{Testing set-up for coupon pull-out. \textbf{A, B} An adjustable vertical restraint arm made from steel and acrylic is used to hold down the samples. \textbf{C} Close-up image showing the vertical restraint arm and coupon attachment.  }\label{figS2}}
\end{figure}

The custom testing frame in Fig. \ref{figS2} was designed for the coupon pull-out tests performed in this study. The frame consists of a support table, a frame, an adjustable arm that prevents vertical movement of the cast MBC, and a coupon attachment mechanism mounted on the load cell of the universal testing machine (UTM). The frame and adjustable arm are both made from 2~mm thick steel plates, where the frame is rigidly connected to the support table. Two offset bolts are used to connect the arm and frame, allowing for vertical adjustment of the restraining arm. An additional 8~mm thick acrylic arm component is connected to the adjustable steel arm to create an opening constrained on two sides. The opening is 8~mm for most coupon tests, where the coupon is placed between the acrylic and steel arms. This constrained opening prevents cone pull-out failures and instead ensures that the failure mechanism will be as close to pure-shear as possible. Making the opening much smaller is not feasible, as it would cause the coupons to contact the arm during pull-out. For coupons thicker than 2~mm, the opening is appropriately adjusted. A single coupon is tested at a time, where the coupon in the MBC mold is placed below the attachment mechanism. The UTM crosshead is lowered, and the attachment mechanism is carefully connected to the coupon, ensuring that the MBC is not disturbed. The vertical adjustment arm is then lowered to achieve firm contact with the MBC, and it is then tightened to the frame. The UTM is then used to perform a coupon pull-out test. The coupon attachment mechanism has a 1.5~mm hole, and when possible, a similar 2~mm hole is drilled into the center of the coupon. A 1~mm diameter metal pin connector is used to connect the two and to pull the coupon upward. This coupon connectivity ensures that only a vertical force is transferred to the coupon. For coupons where it is difficult to incorporate a hole, including the ceramic and textile samples, the coupon is held in place by friction. In those cases, the system is carefully aligned to minimize out-of-plane non-vertical forces on the coupons, and the front piece of the attachment mechanism is manually tightened against the coupon.

Table S.1 presents dimensions and details of the 44 different material coupons tested. The methods for processing and cutting the coupons vary depending on the material. Laser-cut and water-jet-cut samples have the most consistent and repeatable geometries. Other mechanical cut methods are also highly consistent. Dimensions of hand-cut coupons can vary somewhat depending on the type of material. General notes on the different materials and appropriate suppliers, when known, are also included in the table. 

Additional notes on the coupons are listed here: For the textiles, when measuring thickness, the textile is firmly compressed with calipers, while the width and length are measured nominally in an undeformed state. The rubber we test is listed and considered under the plastics as it is a synthetic styrene-butadiene rubber. The quartz used here is not a pure quartz stone, but an engineered product made from stone and resins to make an impermeable countertop surface. 

\textbf{Table S.1} - Coupon materials tested: dimensions, processing, and notes 
\makebox[\textwidth]{\includegraphics[width=1.1\textwidth]{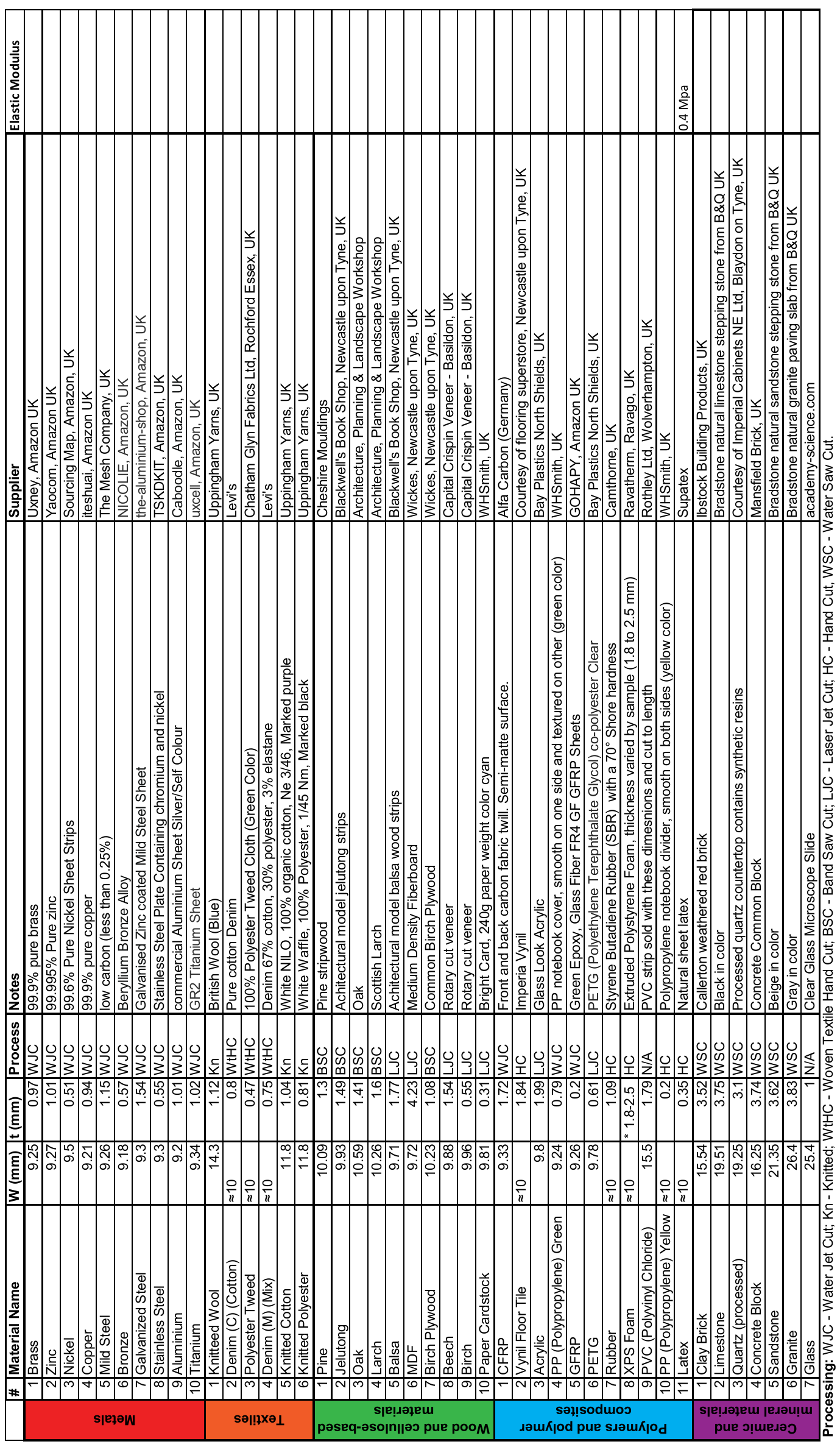}}

\begin{figure}[H]
    \centering
    \makebox[\textwidth]{\includegraphics
    {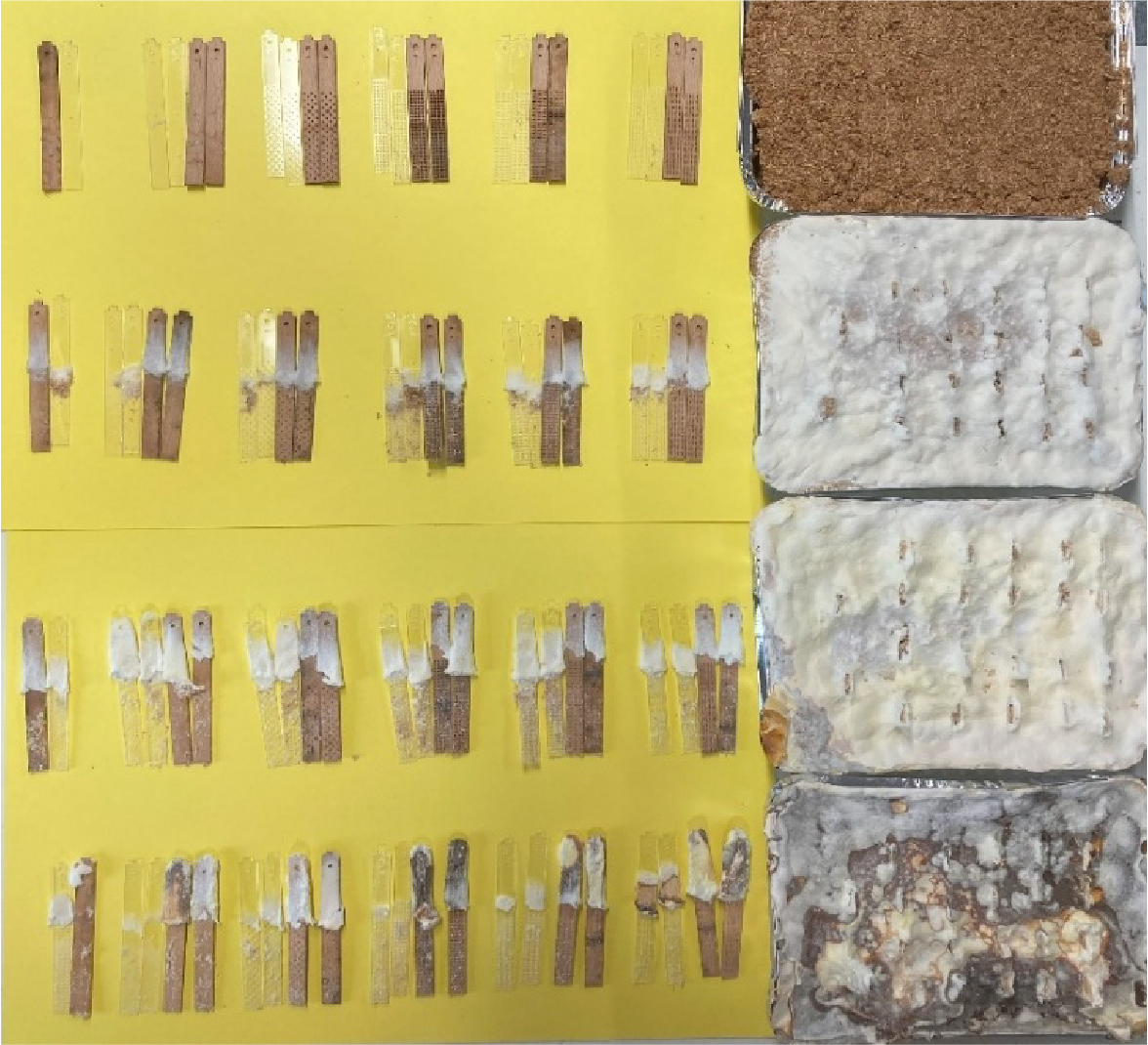}}
    \caption{{Images of MBC grown for 0, 4, 8, and 15 days, with pulled out beech and PETG coupons. }\label{figS3}}
\end{figure}

Most results presented in the paper are obtained after 15 days of growing the MBC. The mycelium density, the color of the mycelium and the bond strength change substantially with the duration of growth. (Fig. 1 and Fig. \ref{figS3}).

\begin{figure}[H]
    \centering
    \makebox[\textwidth]{\includegraphics
    {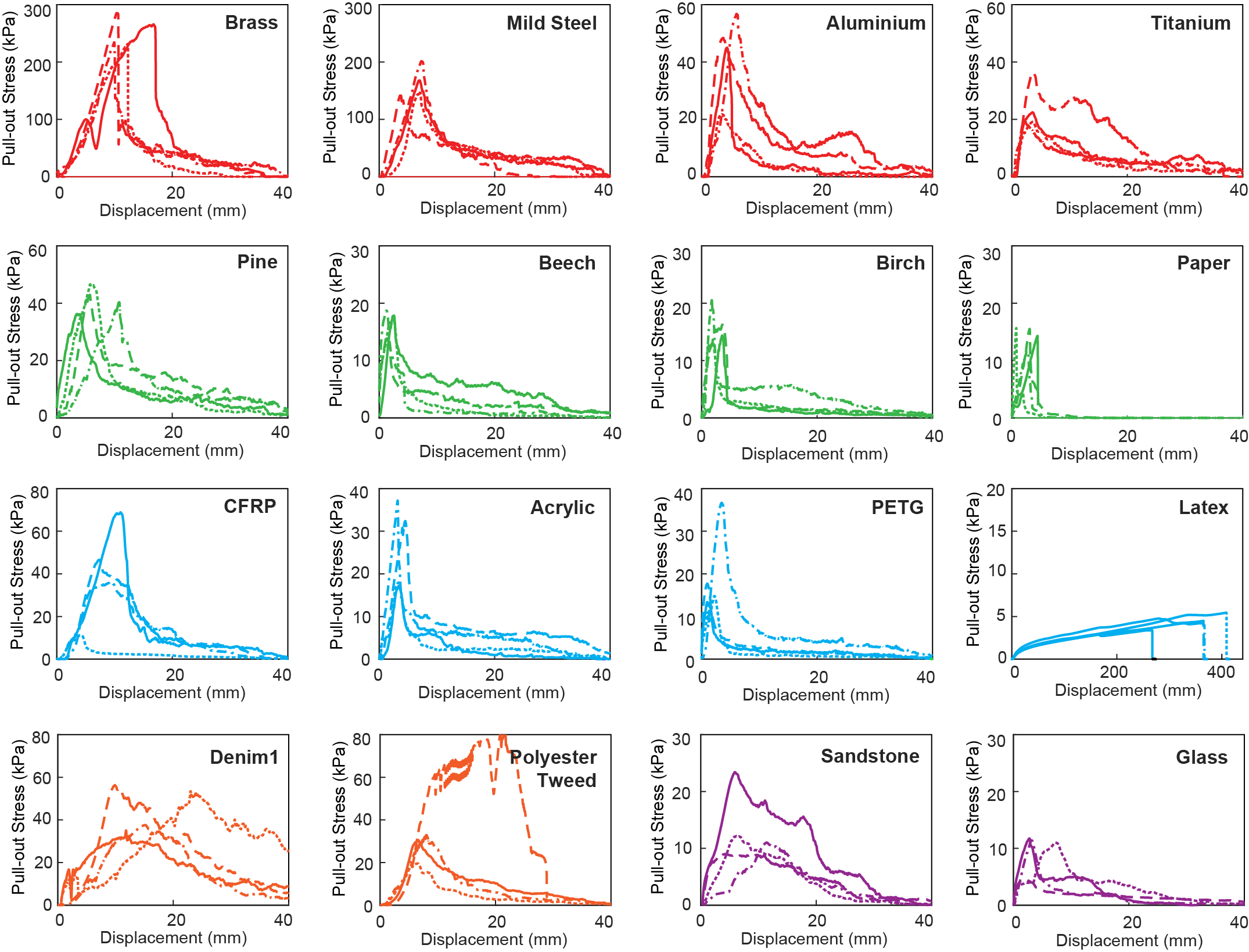}}
    \caption{{Pull-out Stress versus Displacement curves for selected material coupons after 15 days of growth. The different line types correspond to the individual tests. Note that the y-axes of many plots are different.  }\label{figS4}}
\end{figure}

The pull-out stress versus displacement results for sixteen different material coupons are shown in Fig. \ref{figS4}. The magnitude of the pull-out stresses (y-axes) differs substantially between different material types from 200-300~kPa for Brass and Steel, to 5-10~kPa for latex and glass. However, there are general trends that can be observed for many of the tested samples: there is (1) a near-linear regime during initial loading, (2) a peak stress followed by a sharp drop, (3) a steady reduction in stress for displacement from around 10 to 40 mm. Two materials in Fig. \ref{figS4} that do not follow this trend are the paper samples, which break prior to pull-out, and Latex, which experienced a large hyper-elastic deformation prior to pull-out. Stress-displacement curves for textiles also differ, especially for the denim, where while there is a peak force, the force does not decrease rapidly at the end of the test. 

\begin{figure}[H]
    \centering
    \makebox[\textwidth]{\includegraphics[width=1.5\textwidth]
    {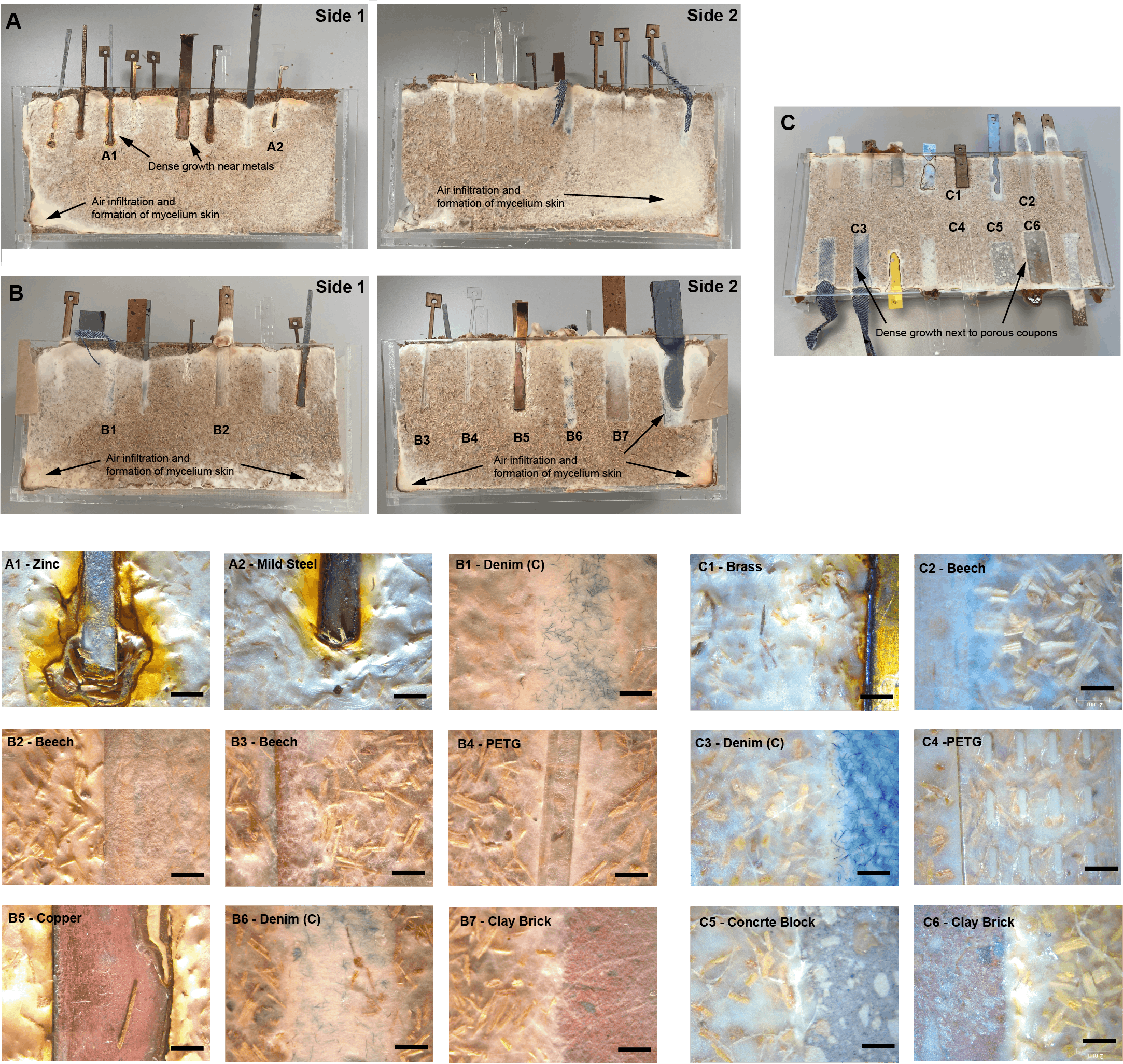}}
    \caption{{Coupons embedded next to a transparent acrylic surface to show local mycelium growth and pull-out mechanics. \textbf{A} and \textbf{B} show molds where coupons were upright during growth, while \textbf{C} shows a mold where coupons were at the bottom of the mold. Numbered images (e.g. A2) show zoomed-in microscope images of growth near selected coupons. Coupons indicated by A1, B2, B4, and B6 were used in Fig. 2 of the main text and in Supplementary Video S.1. }\label{figS5}}
\end{figure}

Figure \ref{figS5} shows the set-up where coupons are grown adjacent to a see-through acrylic panel such that the debonding mechanism can be visually investigated. The molds shown in Fig. \ref{figS5}A and B are grown upward to allow for an environment as close to realistic as that used in mechanical tests. A mushroom skin forms on top of the samples; however, due to air infiltration at the edges of the mold, we sometimes also observe skin forming lower into the MBC. Figure \ref{figS5}C shows an alternative growing set-up, where the coupons were at the bottom of the MBC. Those coupons and the MBC were solidly in contact with the acrylic, thus preventing air infiltration. The overall grown samples, and microscope images of selected coupons show consistent trends, including: (i) enhanced growth around zinc, copper, brass, and steel particles; (ii) no distinctive enhanced growth near other metals, plastics, or wood coupons. (iii) a thicker mycelium growth around the edges of porous denim and brick coupons, especially evident in Fig. \ref{figS5}C. The samples Fig. \ref{figS5}A and B were used to perform the visual tests presented in Fig. 2D-G and Supplementary Video S.1. The mold with coupons was held in place under a stereoscopic microscope, and coupons were manually pulled out. Since the MBC and coupons could not be rigidly held in place, there is some movement of the frame. 

\begin{figure}[H]
    \centering
    \makebox[\textwidth]{\includegraphics
    {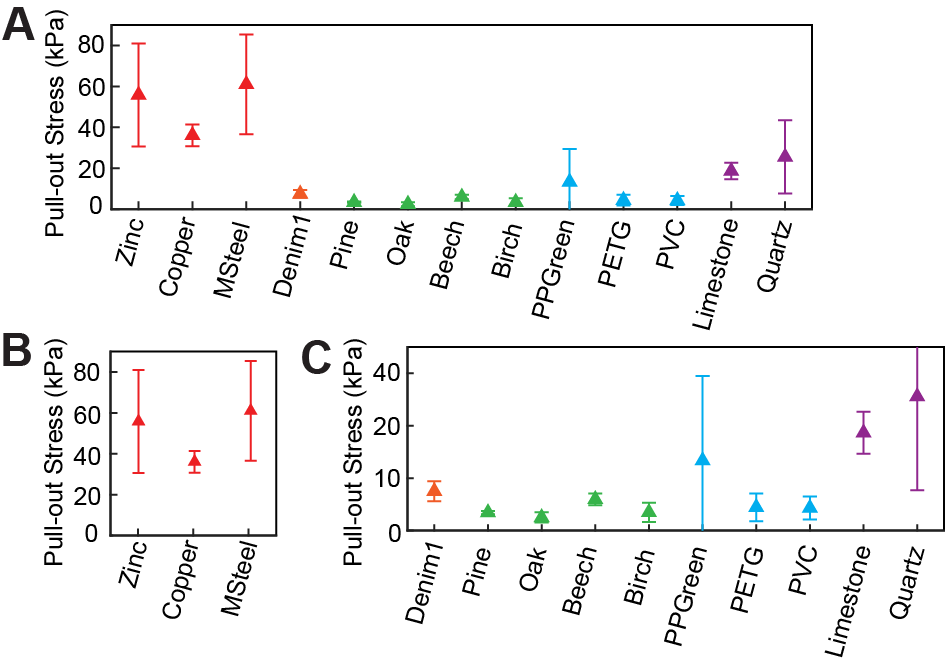}}
    \caption{{Bonding of \textit{Trametes versicolor} MBC with selected material coupons. Peak pull-out stress for \textbf{A} All tested materials, \textbf{B} Metals only, and \textbf{C} materials except metals. While overall bond strength is lower than with \textit{Ganoderma lucidum}, the selected metals again show a substantially higher bond strength. }\label{figS6}}
\end{figure}

\section*{S.3 Mycelium growth with additions}

\begin{figure}[H]
    \centering
    \makebox[\textwidth]{\includegraphics[width=1.5\textwidth]
    {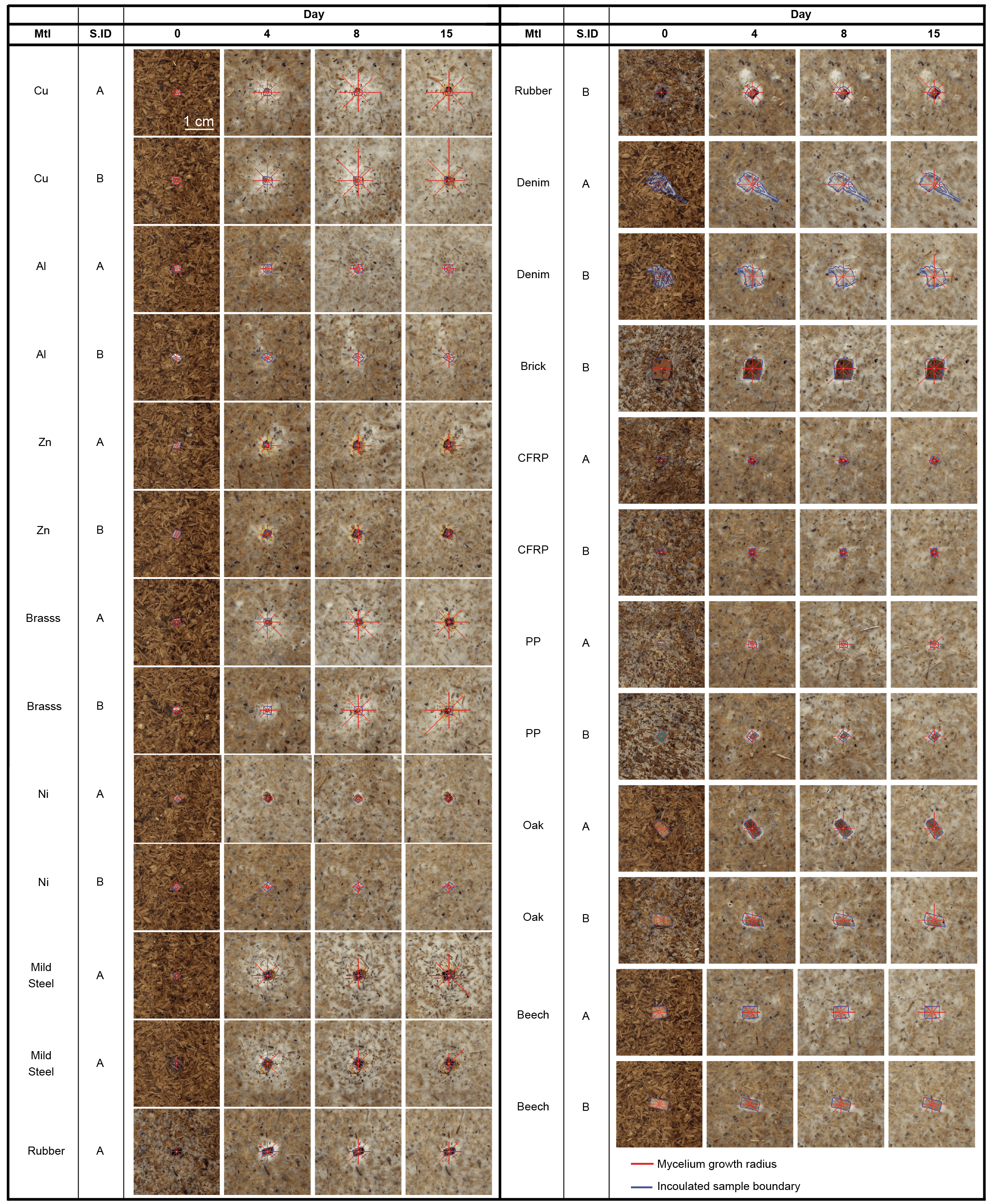}}
    \caption{{Images of mycelium growth around material inclusions, with two samples A and B for each material. The sample boundary and mycelium growth radius obtained from the image analyses are shown. }\label{figS7}}
\end{figure}

Mycelial growth in petri dishes containing various material inclusions is shown in Fig. \ref{figS7}. Pictures of all petri dishes were taken with the same set-up for all days of growth from 0 to 15, however images for only Days 0, 4, 8, and 15 are shown here. Mycelium growth was markedly enhanced around some metallic inclusions, such as copper, mild steel, and brass. Among the non-metallic materials, prominent growth was observed when mycelium grew near the synthetic rubber. Figure \ref{figS9} shows average dense growth around 13 different materials. For all samples, the most rapid growth occurs from Day 1 to Day 4, and most systems reach a stable state around Day 9, after which no substantial growth is observed. 

\begin{figure}[H]
    \centering
    \makebox[\textwidth][c]{%
    \includegraphics{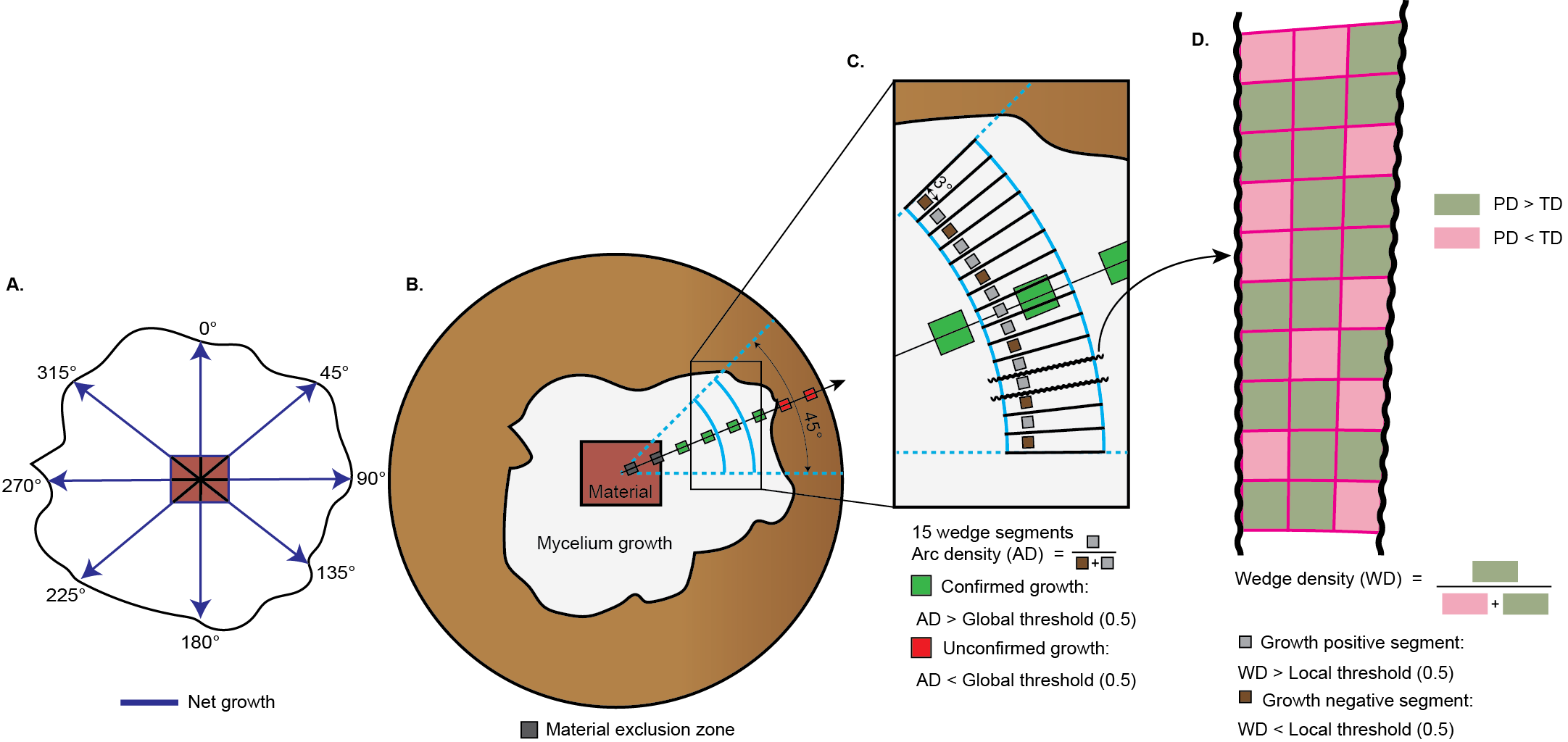}}
    \caption{{Overview of approach used to measure radial mycelium growth from images}. \textbf{A} Mycelium growth was measured as average of the growth in 8 uniform directions from the perimeter of the inoculated sample. \textbf{B} Implementation of a radial sweep with 10px along the $45^\circ$ direction to measure the mycelium growth \textbf{C} Classification of confirmed and unconfirmed growth on a radial arc \textbf{D} Identifying the growth-positive wedge segment by comparing wedge density with the local threshold}\label{figS8}
\end{figure}

We used OpenCV in Python to measure the mycelium in petri dishes photographs as it grows around different materials. The analysis was performed in three phases. 

First, input parameters were gathered to set a consistent geometric reference system throughout the longitudinal image dataset. A Day 0 reference image was analyzed for each material to identify the boundaries of the petri dish, inoculated sample, and the position of a fixed physical marker on the petri dish. For the consecutive days, the boundaries of the petri dish were identified along with the location of the same physical marker to consider any spatial variations of the sample during image capturing. The above parameters were used to outline the boundary of the sample, hereafter defined as the material exclusion zone, as illustrated in Fig. \ref{figS8}.

The second phase of the analysis estimated the threshold intensity for each image to identify the mycelium growth. The threshold density (TD) is calculated from the average background intensity of a 500 x 500-pixel area located above the petri dish and at the image center, using a factor of 1.29. The calibration factor was determined empirically by correlating the background and threshold intensities manually over a 24-image dataset. This thresholding approach allows the analysis to account for variations.  

Finally, all the BGR color images are transformed to 8-bit grayscale images for further analysis. Thereafter, the algorithm identifies the growth of the mycelium measured along eight directions uniformly from the center of the inoculated sample. Along each direction, a radial sweep was implemented from the boundary of the sample with an increment of 10 pixels. At each radial position, the respective arc is divided into 15 wedge segments to consider the fragmentary nature of the hyphal network. The wedge density (WD) is determined for each wedge segment as the ratio of pixels having a pixel density (PD) greater than the TD to the total number of pixels in the corresponding wedge. If the WD exceeds $50\%$, it is categorized as a growth-positive segment, indicating there is positive growth in the region. This criterion is selected to account for the co-occurrence of the darker substrate and bright dense mycelium network in the same region. Following this, arc density (AD) is measured for the respective arc as the percentage of the growth-positive wedge segments relative to the total number of the wedge segments. If arc density goes beyond the global threshold of $50\%$, the radial increment of 10px confirms the mycelium growth. The simulation applies a simple moving average to alleviate the underestimation of the growth resulting from the local discontinuous mycelia growth. It uses the First-In-First-Out (FIFO) sliding window of five steps, a 50-pixel radial window, to calculate the moving average. The algorithm terminates if the moving average is lower than the $50\%$ global threshold. It records the mycelium growth radius from the perimeter of the inoculated sample in that respective direction as it terminates. The average of the mycelium growth radius along eight directions is reported as the final growth radius of the sample. This robust simulation allows for determining the mycelium growth, accounting for the discontinuous nature of the hyphal network. 

Experiments on mycelium interaction with mild steel, zinc, and brass demonstrated a dark zone, plausibly developing from the surface oxidation processes, near the perimeter of the inoculated sample. The simulation accounts for this effect and executes a jump mode for these materials, wherein radial mycelium growth measurement is activated if AD in the first 50 pixels exceeds its global threshold of $50\%$, signifying the evident mycelium growth. Aggregated results from the image analysis show the average net mycelium growth around different particle inclusions.

\begin{figure}[H]
    \centering
    \makebox[\textwidth]{\includegraphics[width=1.089\textwidth]
    {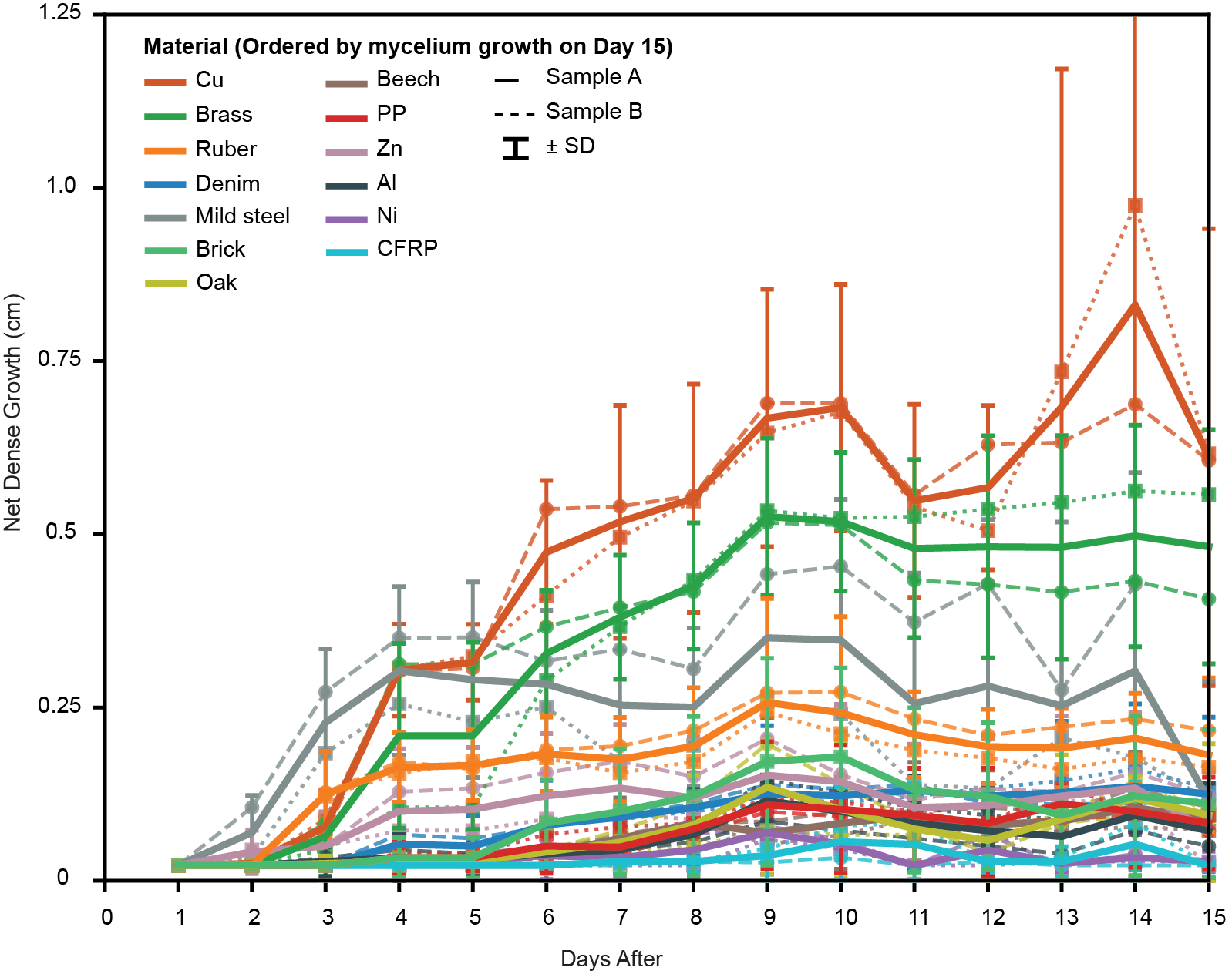}}
    \caption{{Average dense mycelium radial growth around the various material inclusions over a 15-day period. The solid lines indicate average growth, while dashed and dotted lines represent individual sample replicates. Error bars denote standard deviations. Select materials are used in Fig. 3A,H }\label{figS9}}
\end{figure}

\begin{figure}[H]
    \centering
    \makebox[\textwidth]{\includegraphics[width=1.4\textwidth]
    {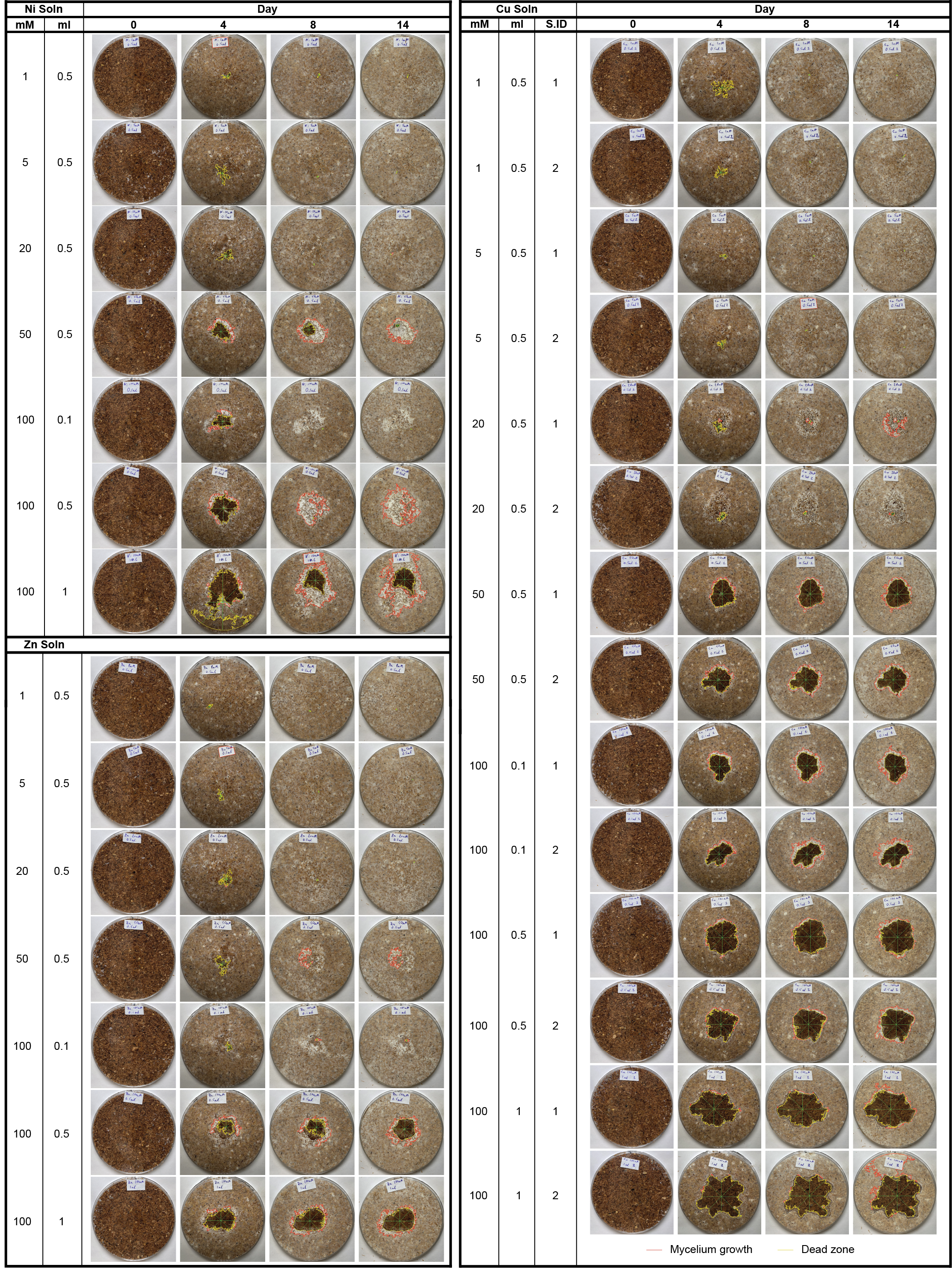}}
    \caption{{Images of the mycelium growth around dosing sites with NiSO\textsubscript{4}, ZnCl\textsubscript{2}, and CuSO\textsubscript{4} salt solutions. The images show different concentrations and dosing volumes. Mycelium growth and dead zones obtained from image analyses are shown.}\label{figS10}}
\end{figure}

Mycelium interaction with metallic salt solutions showed concentration-specific growth. For the CuSO\textsubscript{4} solutions, the replicated sample exhibited a uniform response, with no distinct growth pattern at lower concentrations (1~mM, and 5~mM), a region of uniformly enhanced growth at 20~mM and dead regions at higher concentrations (50~mM, 100~mM) (Fig. \ref{figS10}). At high concentrations, mycelium inhibits growth in the dead region locally but enhances growth around the dead region. In the case of NiSO\textsubscript{4}, uniform growth is observed at 50~mM, and at 0.1~mL of 100~mM. At higher volumes of 100~mM concentrations, a similar dead region is initially observed but mycelium eventually grows inside the dead region. MBCs dosed with ZnCl\textsubscript{2}  showed a similar recovery pattern for 50~mM and 100~mM at low volumes (0.1 mL). However, at higher concentrations and higher volumes (0.5 mL, 1 mL) the growth was only enhanced around the dead region.

The growth behavior for MBCs dosed with FeSO\textsubscript{4} demonstrated similarity to CuSO\textsubscript{4} at lower concentrations (1 mM, 5 mM) and similarity to NiSO\textsubscript{4} with a dead region and recovery of growth over the period at higher concentrations (100 mM). Experimentation with a combination of metallic salt solutions (NiSO\textsubscript{4}, ZnCl\textsubscript{2},  CuSO\textsubscript{4}, and FeSO\textsubscript{4}) showed that the growth response depends on the concentration and volume of the salt solution, but no notably enhanced growth was observed.    

Further, study on grain salt inclusions of different sizes, small (S) and large (L) reveals the formation of dead zone with surrounding mycelium growth. In particular, small size grains of FeSO\textsubscript{4} and NiSO\textsubscript{4} allowed the recovery of mycelium growth inside the initially inhibited zone. In contrast, ZnCl\textsubscript{2} of small grains demonstrated no significant change in the growth pattern. Overall, the study suggests at different concentrations of metallic solutions mycelium interacts with a unique behavior. Particles of CuSO\textsubscript{4}, and high concentrations of ZnCl\textsubscript{2} and NiSO\textsubscript{4} showed enhanced mycelium growth on the perimeter of the dead zone, that seemed more pronounced than with any of the dissolved dosings.

\newpage
\begin{figure}[H]
    \centering
    \makebox[\textwidth]{\includegraphics[width=1.4\textwidth]
    {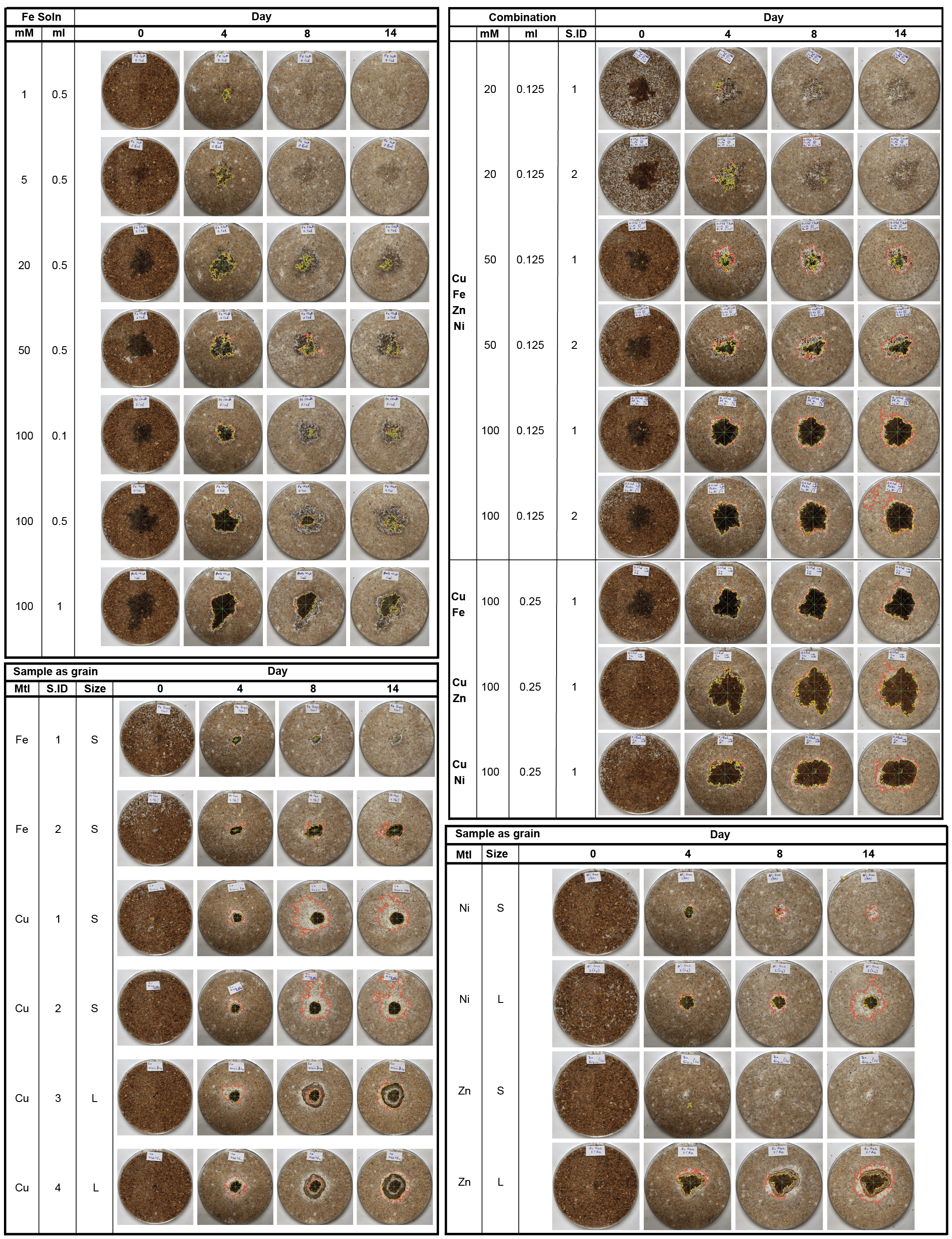}}
    \caption{{Images of mycelium growth around dosing with FeSO\textsubscript{4} salt solution, around different combinations of salt solutions, and around different sizes of grain particles.}\label{figS11}}
\end{figure}

\section*{S.4 Scanning electron microscopy images}
This section presents more Scanning Electron Microscopy (SEM) images than those presented in the main paper, and provides additional discussion on the presented data. Details on the sample preparation and SEM imaging techniques are provided in the Methods section. All samples presented were taken from MBCs grown for 15 days.

\begin{figure}[H]
    \centering
    \makebox[\textwidth]{\includegraphics
    {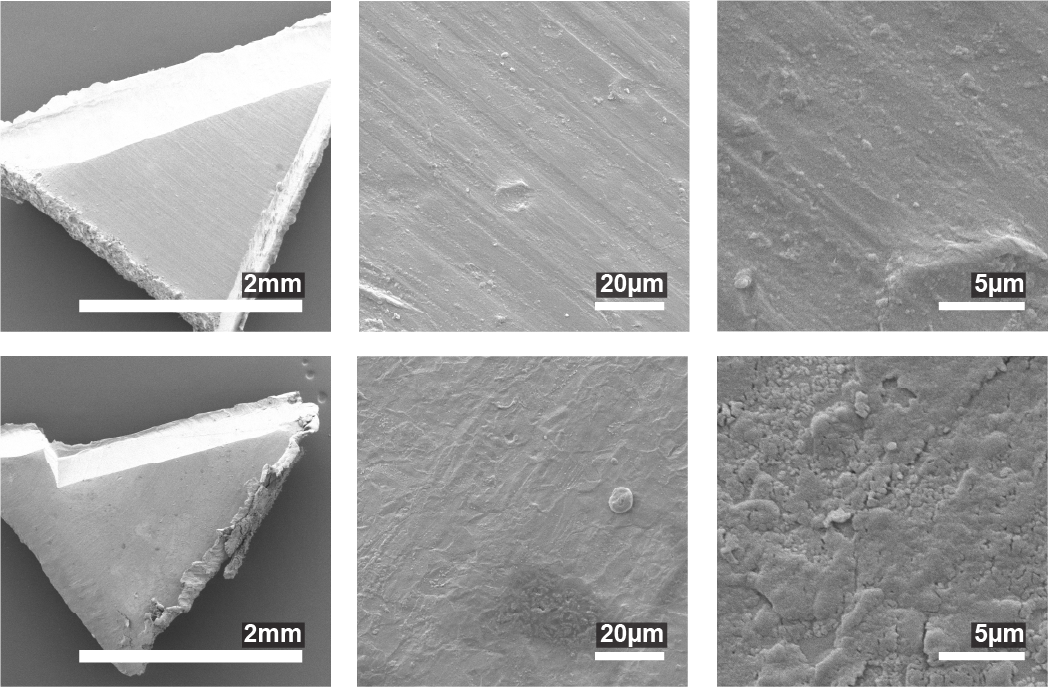}}
    \caption{{\textbf{SEM images of copper particles}. The top is a particle in a pristine, unaltered state, while the bottom is a particle after 15 days of bio-etching in an MBC. }\label{figS12}}
\end{figure}

Figure \ref{figS12} shows images of samples from copper coupons, where the top images are of a pristine, unaltered sample, and the bottom images are of a sample bio-etched by the mycelium. The samples are obtained from a single coupon used in pull-out tests, where we simply cut wedges from different parts of the coupon. At low magnification, the surfaces look similar, but at 10,000 times magnification, there are signs of surface degradation resembling chemical etching or pitting. The highly acidic environment created by the mycelium growth and additional compounds secreted likely caused this degradation.

\begin{figure}[H]
    \centering
    \makebox[\textwidth]{\includegraphics[width=0.9\textwidth]
    {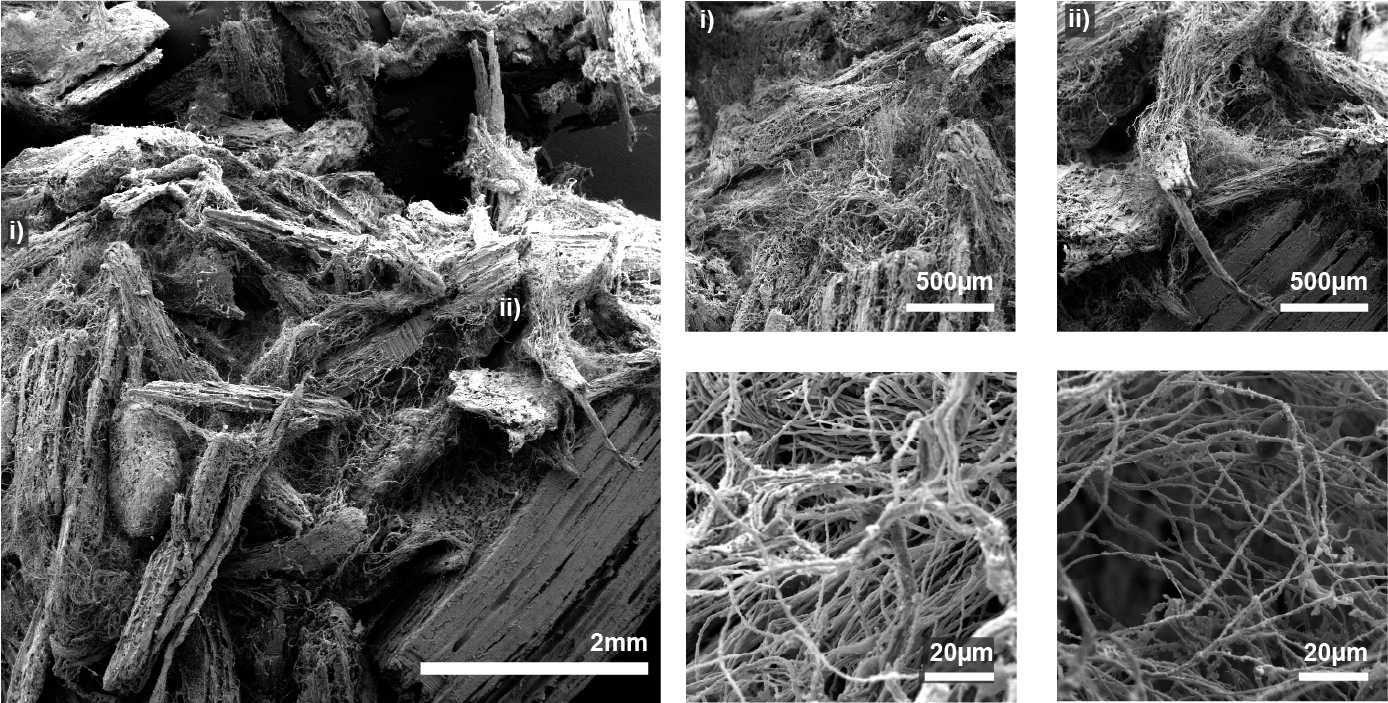}}
    \caption{{\textbf{SEM images of a base MBC with beechwood sawdust, including a large chunk of beechwood.} A wide-view of the sample is shown on the left, with zoomed-in locations as indicated on the right. Bottom images are zoomed in at the center of the corresponding image above.}\label{figS13}}
\end{figure}

Figure \ref{figS13} shows images of mycelium growth within the sawdust substrate of the MBC. The sample includes a large beechwood particle on the lower right. There are no distinct features or particularly dense growth visible in this sample. Mycelium is distributed throughout with medium densities in all regions of the sample. Hyphae do not appear to be particularly compacted or densified.

\begin{figure}[H]
    \centering
    \makebox[\textwidth]{\includegraphics[width=1.5\textwidth]
    {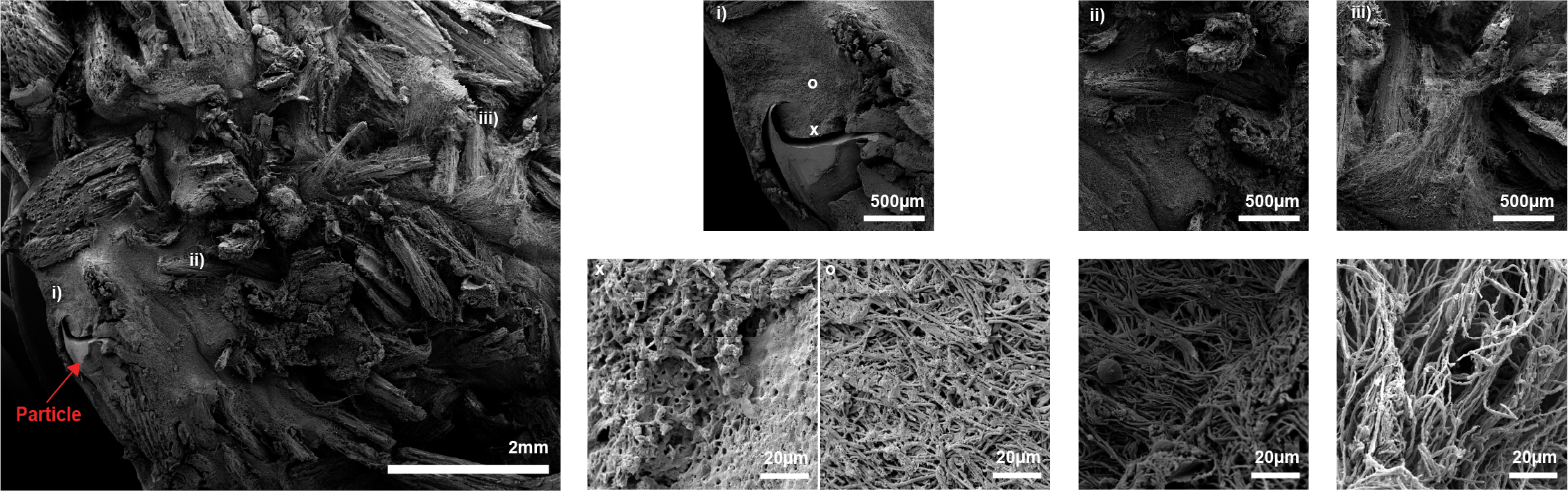}}
    \caption{{\textbf{SEM images of MBC with a single copper particle.} A wide-view of the sample is shown on the left, with zoomed-in locations as indicated on the right. Bottom images are zoomed in at the center of the corresponding image above.}\label{figS14}}
\end{figure}

SEM images of mycelium growth near a small copper particle are presented in Fig. \ref{figS14}. The wide-view image shows dense mycelium growth, especially within 2~mm from the particle. In this region, there are no apparent gaps between sawdust particles, and the region is densely colonized. Higher resolution images within 0.5~mm from the particle show dense mycelium hyphae. Directly next to the particle (Fig. \ref{figS14} i) x) there is a highly densified region of organic growth, where some voids are visible, but individual mycelium hyphae are not readily discernible. This region may also contain some mineralized material. Just slightly farther out at point Fig. \ref{figS14} i) o, the dense growth can be readily observed, with a high-density mycelium hyphae network present. In contrast to the plain sawdust sample in Fig. \ref{figS13}, the view is fully colonized and covered by mycelium and hyphae are closely packed together, separated by gaps of only a few microns. As we move to 2~mm from the particle, in Fig. \ref{figS14} ii), the mycelium density decreases, but it is still denser than the control sawdust system. At 6~mm from the particle, mycelium growth does not appear to be significantly affected by the presence of the copper particle.

\begin{figure}[H]
    \centering
    \makebox[\textwidth]{\includegraphics[width=1.5\textwidth]
    {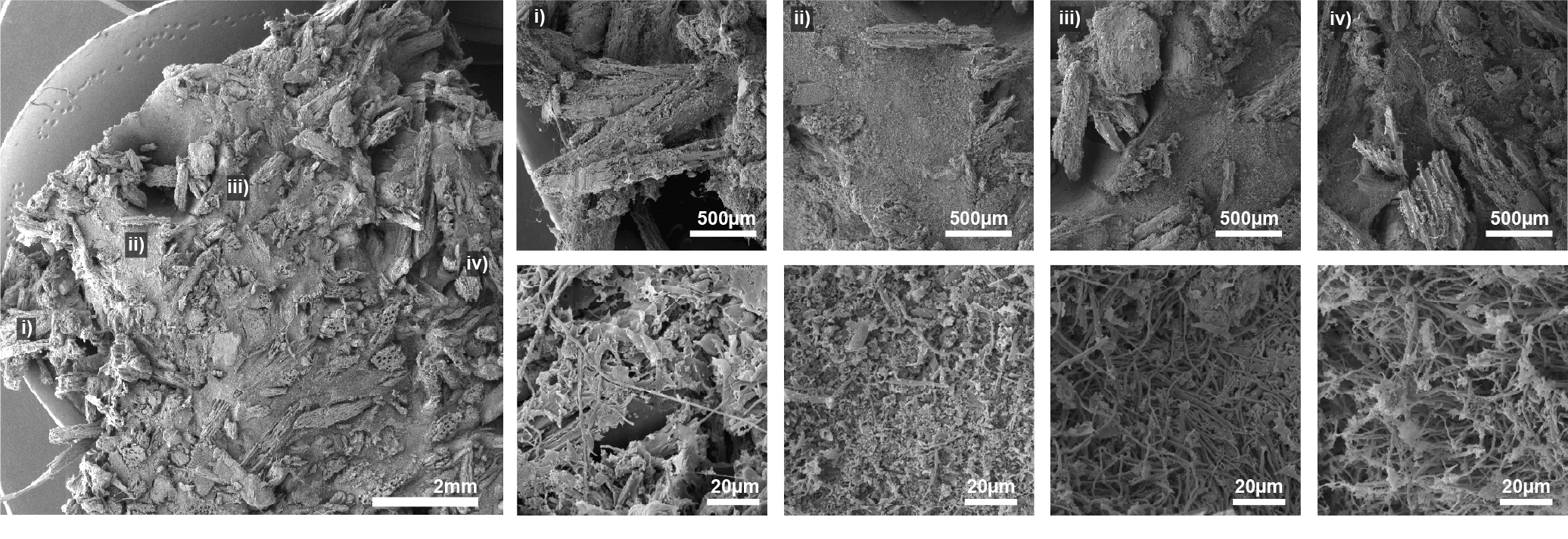}}
    \caption{{\textbf{SEM images of MBC around a high concentration, 0.1~mL 100~mM of CuSO\textsubscript{4}.} A wide-view of the sample is shown on the left, with zoomed-in locations as indicated on the right. Bottom images are zoomed in at the center of the corresponding image above.}\label{figS15}}
\end{figure}

Figure \ref{figS15} shows SEM images of mycelium growth in a region that was dosed with 0.1~mL of a high-concentration 100~mM of CuSO\textsubscript{4}. A schematic representing the sample is shown in Fig. 3B. Image Fig. \ref{figS15} i) is taken in the region that is largely devoid of mycelium growth, where high copper concentrations are assumed to be toxic. While some mycelium hyphae and organic growth are visible there, the region is sparsely colonized. At point ii) of Fig. \ref{figS15} there is dense organic growth similar to that observed directly next to the copper particle in Fig. \ref{figS14} i) x. As we move farther away from the point of dosing (Fig. \ref{figS15} iii and iv), we observe a reduction in the mycelium density.

\begin{figure}[H]
    \centering
    \makebox[\textwidth]{\includegraphics[width=1.5\textwidth]
    {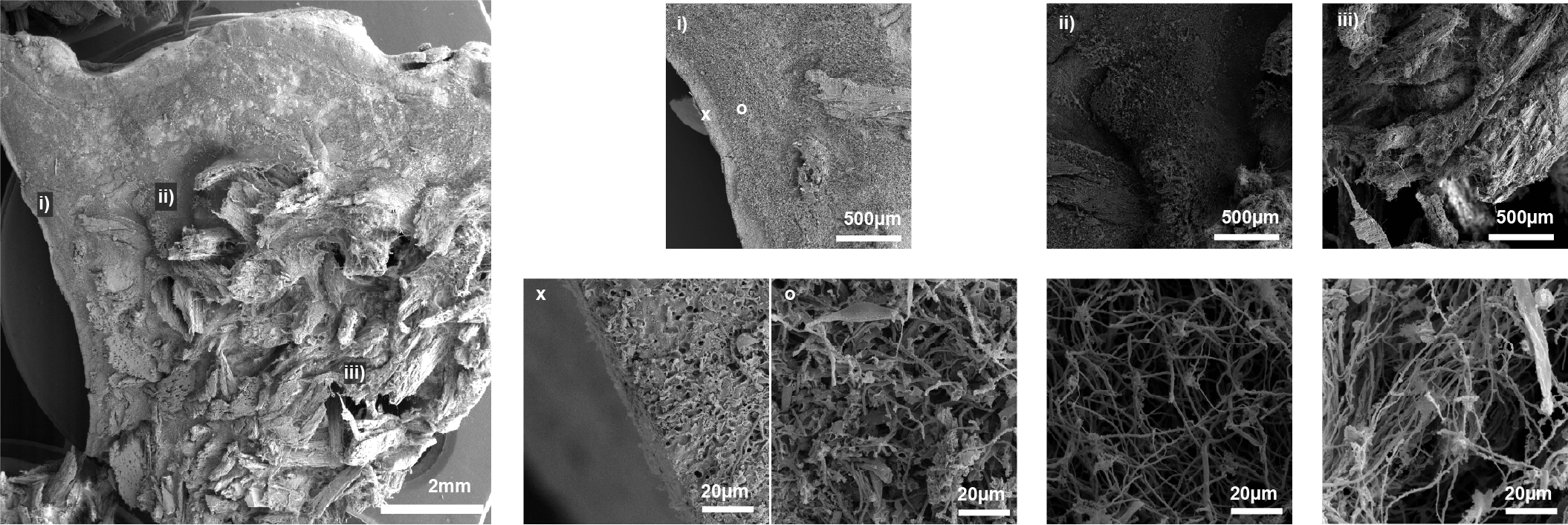}}
    \caption{{\textbf{SEM images of an MBC grown next to a copper coupon.} A wide-view of the sample is shown on the left, with zoomed-in locations as indicated on the right. Bottom images are zoomed in at the center of the corresponding image above.}\label{figS16}}
\end{figure}

Figure \ref{figS16} shows SEM images of mycelium growth directly adjacent to a copper coupon, where a schematic of the sample is shown in Fig. 3C of the main text. This sample is obtained by carefully cutting and peeling the MBC from the coupon surface. The left edge of the sample was initially straight, but curved slightly during the fixation and drying process. Similar growth trends as with the copper particle are also observed here with highly densified growth directly next to the particle and sparser growth farther away. The top of the sample includes the mycelium skin which also appears to be a denser growth, than the mycelium within the MBC. 

\begin{figure}[H]
    \centering
    \makebox[\textwidth]{\includegraphics[width=1.1\textwidth]
    {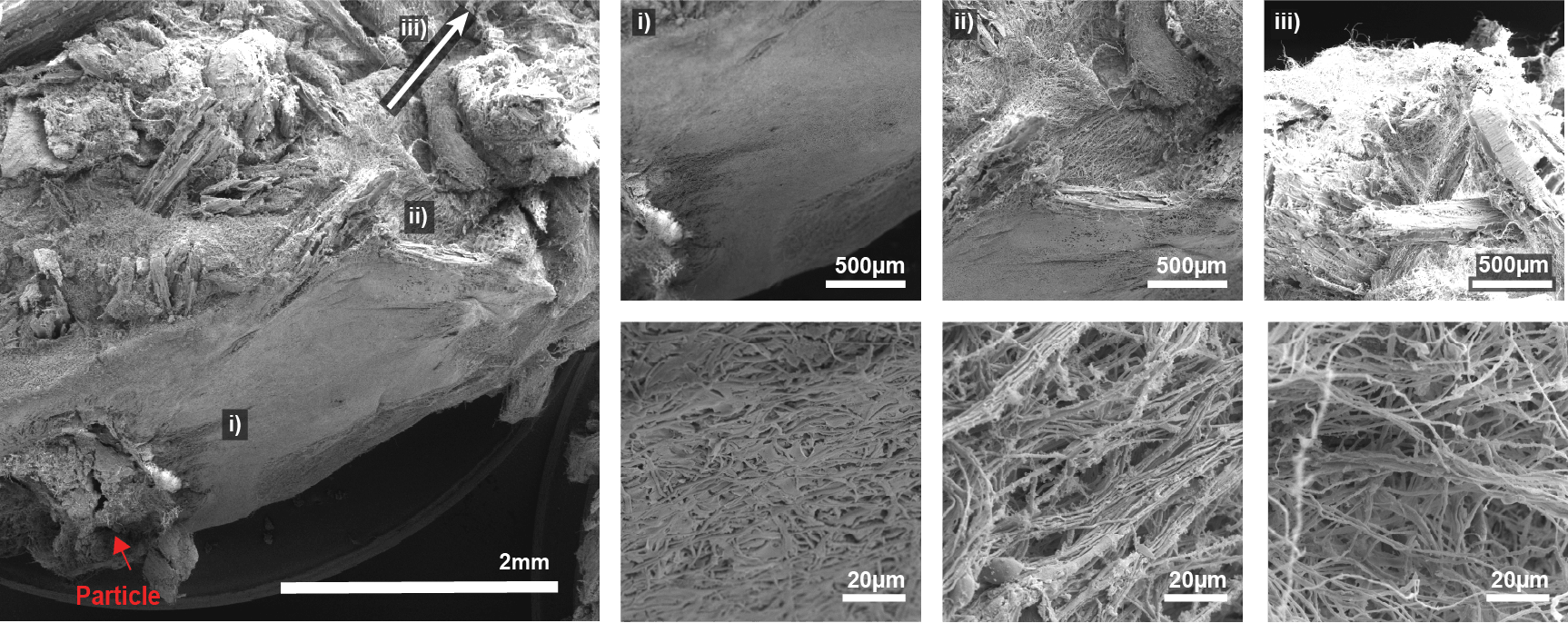}}
    \caption{{\textbf{SEM images of MBC with a single mild steel particle.} A wide-view of the sample is shown on the left, with zoomed-in locations as indicated on the right. Bottom images are zoomed in at the center of the corresponding image above.}\label{figS17}}
\end{figure}

\begin{figure}[H]
    \centering
    \makebox[\textwidth]{\includegraphics[width=1.1\textwidth]
    {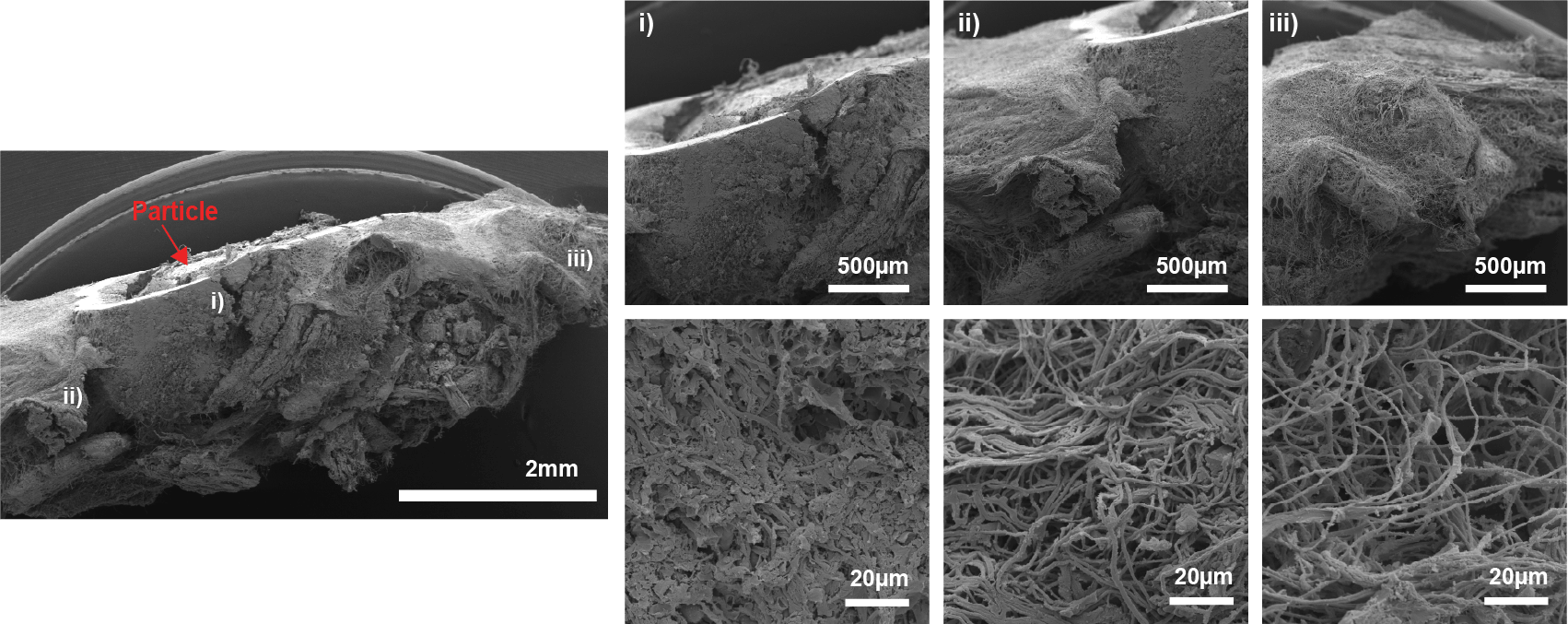}}
    \caption{{\textbf{SEM images of MBC with a single zinc particle.} A wide-view of the sample is shown on the left, with zoomed-in locations as indicated on the right. Bottom images are zoomed in at the center of the corresponding image above.}\label{figS18}}
\end{figure}

Figures \ref{figS17} and \ref{figS18} show SEM images of the MBC growth around mild steel and zinc particles, respectively. These two metals also result in mycelium growth characteristics similar to those observed with the copper, where there is a region of dense growth near the particle, and sequentially reducing density moving farther from the inclusion.

\begin{figure}[H]
    \centering
    \makebox[\textwidth]{\includegraphics[width=0.9\textwidth]
    {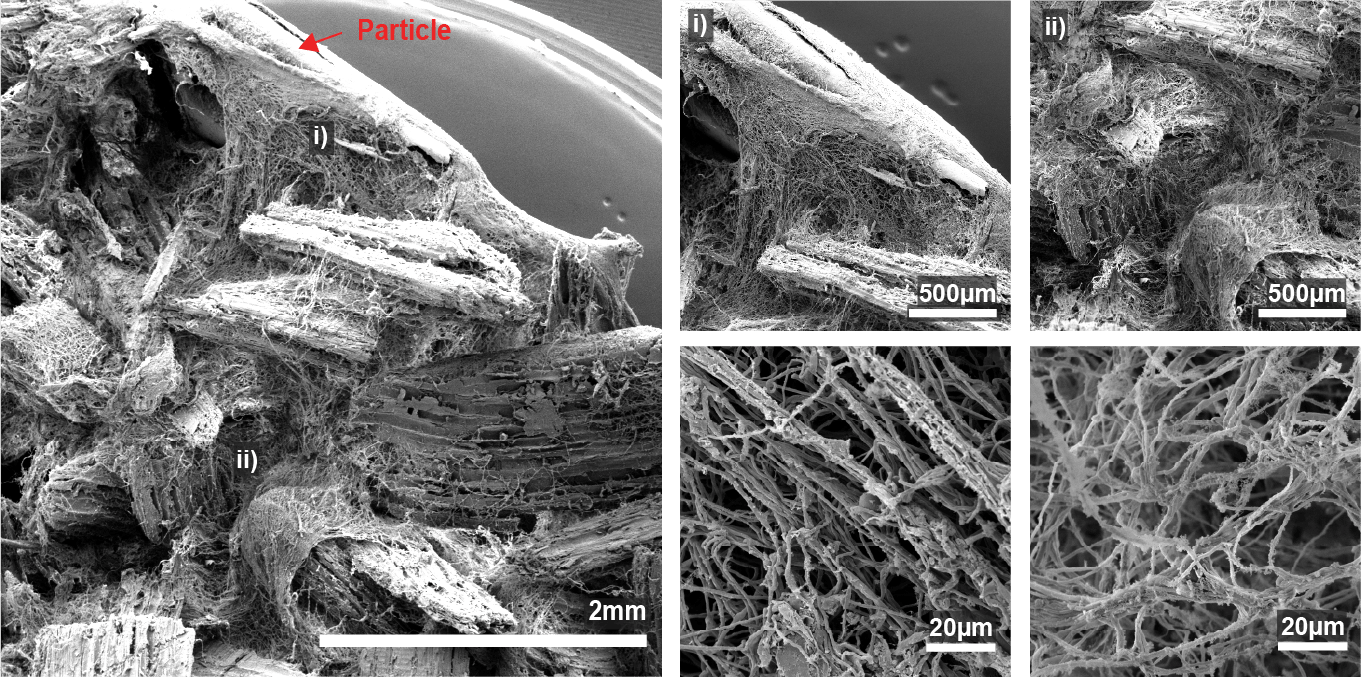}}
    \caption{{\textbf{SEM images of MBC with a single aluminum particle.} A wide-view of the sample is shown on the left, with zoomed-in locations as indicated on the right. Bottom images are zoomed in at the center of the corresponding image above.}\label{figS19}}
\end{figure}

SEM images of the MBC growth around an aluminum particle are shown in Fig. \ref{figS19}. For this sample, there is no region that shows denser growth, and the overall mycelium density appears to be similar to that of the plain sawdust MBC. 

\begin{figure}[H]
    \centering
    \makebox[\textwidth]{\includegraphics
    {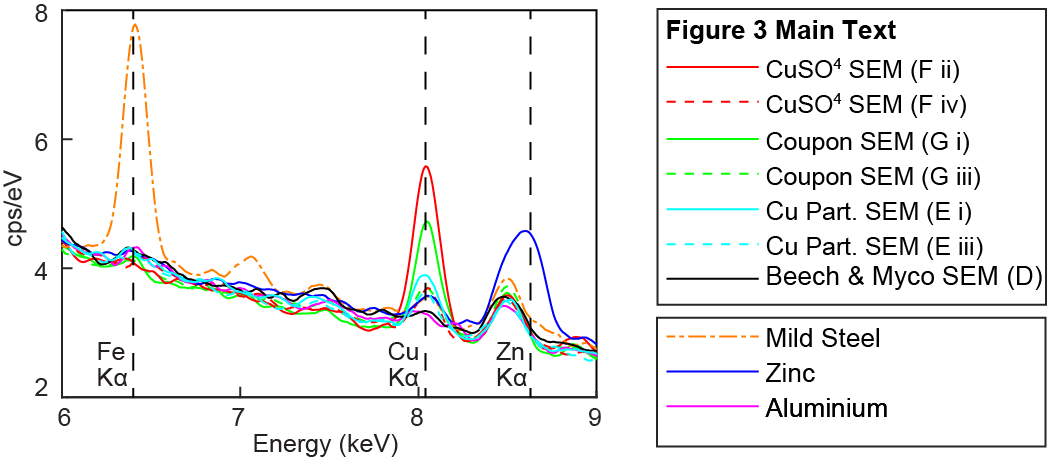}}
    \caption{{SEM Elemental analysis of MBCs with different inclusions. Results from Fig. 3K are replicated, and additional results for cases with particles of mild steel, zinc, and aluminum are shown. }\label{figS20}}
\end{figure}

\section*{S.5 Mycelium bond strength with copper additions}
\begin{figure}[H]
    \centering
    \makebox[\textwidth]{\includegraphics
    {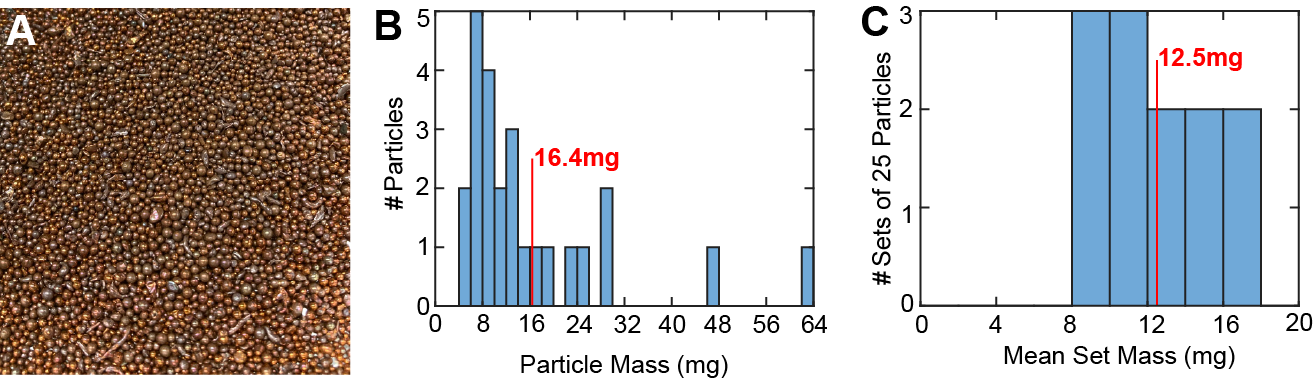}}
    \caption{{\textbf{A} Image of copper shot particles. \textbf{B} Histogram showing mass measured for 25 individual particles. \textbf{C} Histogram showing average mass of 12 sets of 25 particles each. }\label{figS21}}
\end{figure}

For our tests in Fig. 4, we supplement using solid copper shot particles (Fig. \ref{figS21}) to avoid altering the water content of the MBC. Copper shot was purchased from Fisher Scientific, UK., with specified sizes of 0.8-2~mm, 99.5\% metals basis (CAS: 7440-50-8). To approximate the number of individual particles added to the substrate, we obtain an average mass of the particles by weighing them using a Sartorius analytical balance with 0.1~mg readability. We first measure 25 individual particles and obtain an average particle mass of 16.4~mg (Fig. \ref{figS21}B). The particle data seem to follow an overall lognormal or Weibull distribution. However there is a reasonable cluster of particle masses around the average, and we thus decide to use only the average mass as a guide rather than trying to characterize the full distribution. To reduce the accumulation of errors from small measurements, we next measure 12 sets of 25 particles each (Fig. \ref{figS21} C). We obtain an average particle mass of 12.5~mg which we assume to be more reliable than the earlier estimate. We add copper shot by mass, so to obtain a distribution of about 1 particle per cm$^3$, we add 103~g $\approx$ 8240 particles for a bag of substrate that creates approximately 8250 cm$^3$ of material. Figure \ref{figS22} repeats results of supplemented bonding tests from Fig. 4, and includes results for metal, plastic, and ceramic coupons. Bond strength for the metals, plastic, and ceramic coupons is not meaningfully enhanced by supplementation with copper shot particles.

\begin{figure}[H]
    \centering
    \makebox[\textwidth]{\includegraphics
    {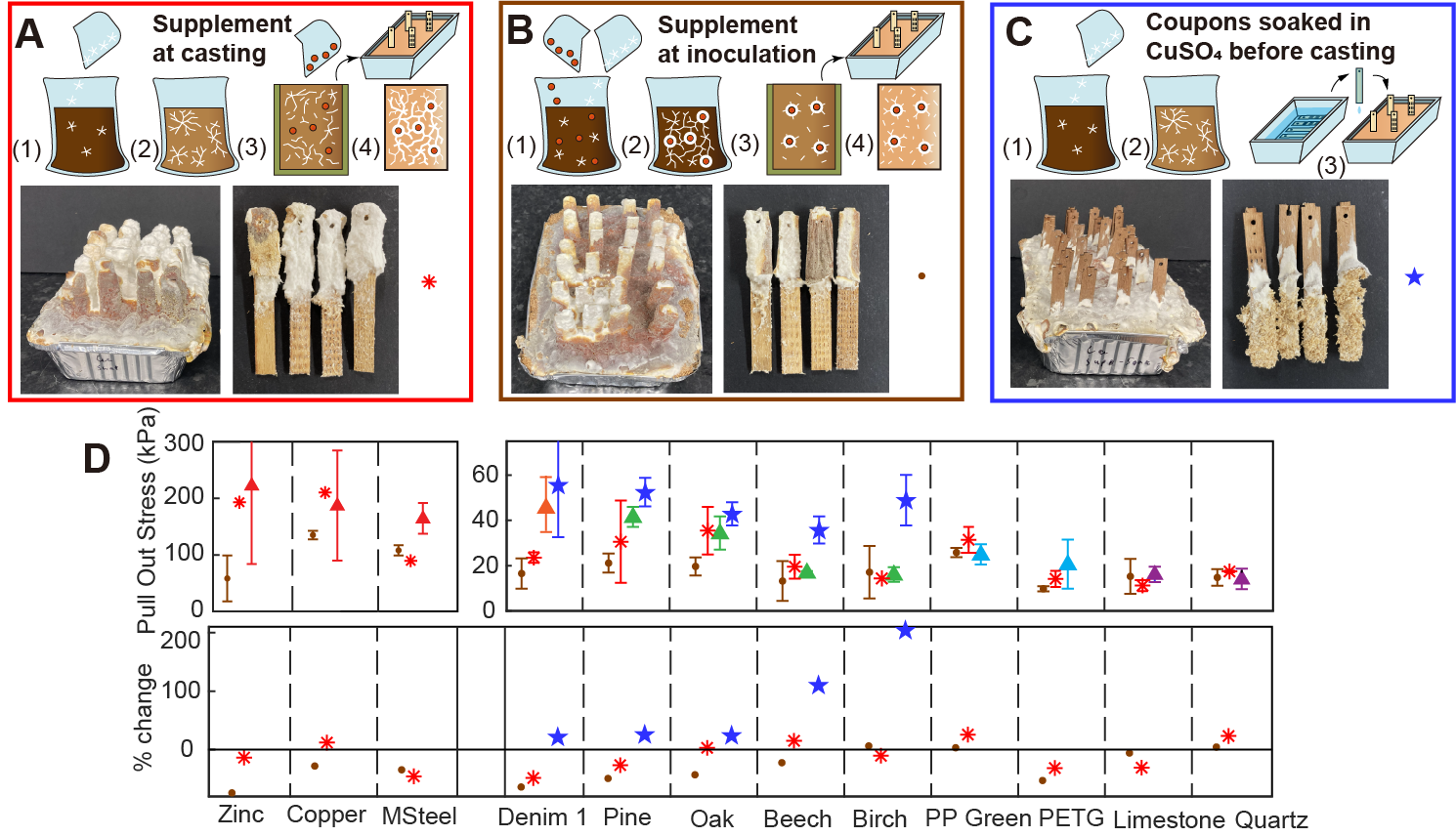}}
    \caption{{Pull-out stress of coupons pulled from MBCs with copper additions. Growth with \textbf{A} Copper shot particles added at casting, \textbf{B} Copper shot particles added at inoculation, and \textbf{C} Coupons pre-soaked in a 50 mM CuSO\textsubscript{4} solution prior to casting. \textbf{D} Pull-out stress for coupons with original and copper-supplemented growth conditions. The percentage change for the copper-supplemented growth compared to the original growth conditions is shown below. }\label{figS22}}
\end{figure}

\section*{S.6 Physical applications and testing of bio-hybrid composite systems}
\begin{figure}[H]
    \centering
    \makebox[\textwidth]{\includegraphics[width=1.4\textwidth]
    {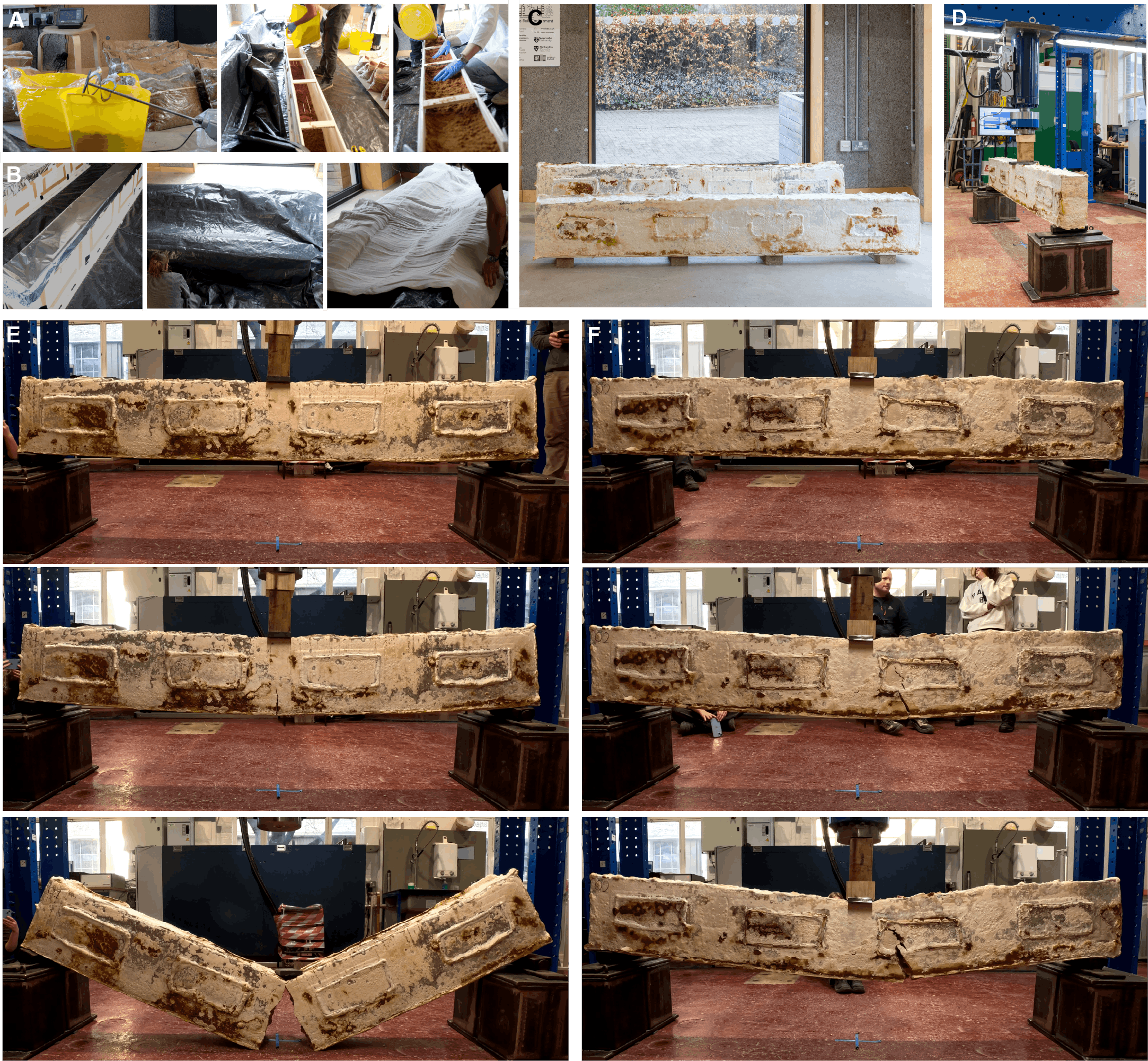}}
    \caption{{\textbf{Large Scale Beam.} \textbf{A} Casting of mycelium in molds. \textbf{B} Covering of beams during growth. \textbf{C} Drying conditions for beams. \textbf{D} Testing beam in 3-point bending. Testing images of \textbf{E} Unreinforced and \textbf{F} Reinforced beams. The top image shows the initial configuration, the middle image shows the emergence of cracks before failure, and the bottom image shows damage at the end of the experiment.   }\label{figS23}}
\end{figure}

The large-scale beams are cast in molds made of plywood and lined with polyethylene to allow for easier demolding (Fig. \ref{figS23}). The pre-grown MBC is broken prior to casting and is placed sequentially in the beam. While casting was not done in an aseptic field, general hygienic protocols were used where, prior to contact with the MBC, the molds, equipment, and worker gloves were sanitized with 70\% (v/v) aqueous isopropanol. The molds had side openings, which were opened 4 days after casting, and the sides of the mold were removed 7 days after casting. These steps were taken to provide the mycelium deeper within the beam with access to oxygen, such that the internal parts of the beam could grow evenly. During this growth stage the beams were first covered with foil, then plastic tarps to maintain humidity, and finally with heating blankets to maintain a temperature under the tarps of around $25^{\circ}$C. Two weeks after casting, the molds are entirely removed, and the beams are lifted onto blocks to allow for full air circulation around the bottom of the beam to allow the systems to air dry. The temperature in the room where the beams were dried was warmed to $25^{\circ}$C (in November 2025). Because of the large amount of moisture from the beams, it took over a week for the relative humidity in the room to reduce to below 25\%, thus we believe additional mycelium growth occurred for the week after demolding. The beams air-dried for another three weeks, and the relative humidity in the room stayed at around 15\% for this drying period. 

The beams were tested in three-point bending with an Avery-Denison 250kN uniaxial testing frame. Roller supports are placed at the two ends, spaced at 2.2 meters apart, and the load is applied with a 10~cm wide metal plate at the mid-span. To compensate for limitations to the vertical travel distance of the testing frame, a stack of wood blocks was positioned on top of the metal plate to act as a contact point. The plate and blocks weighed 6~kg, which was not taken into account for the results presented in Fig. 5. Additionally the self-weight of the beams is not accounted for in considering the total capacity. Thus, the total beam capacities including the blocks would be around 59~N higher, and by approximately 0.2kN if self-weight was assumed as a midspan load. The beams were loaded with displacement control at a rate of 1 mm/sec, and testing was stopped when it was evident that the peak capacity was reached.

\begin{figure}[H]
    \centering
    \makebox[\textwidth]{\includegraphics[width=1.4\textwidth]
    {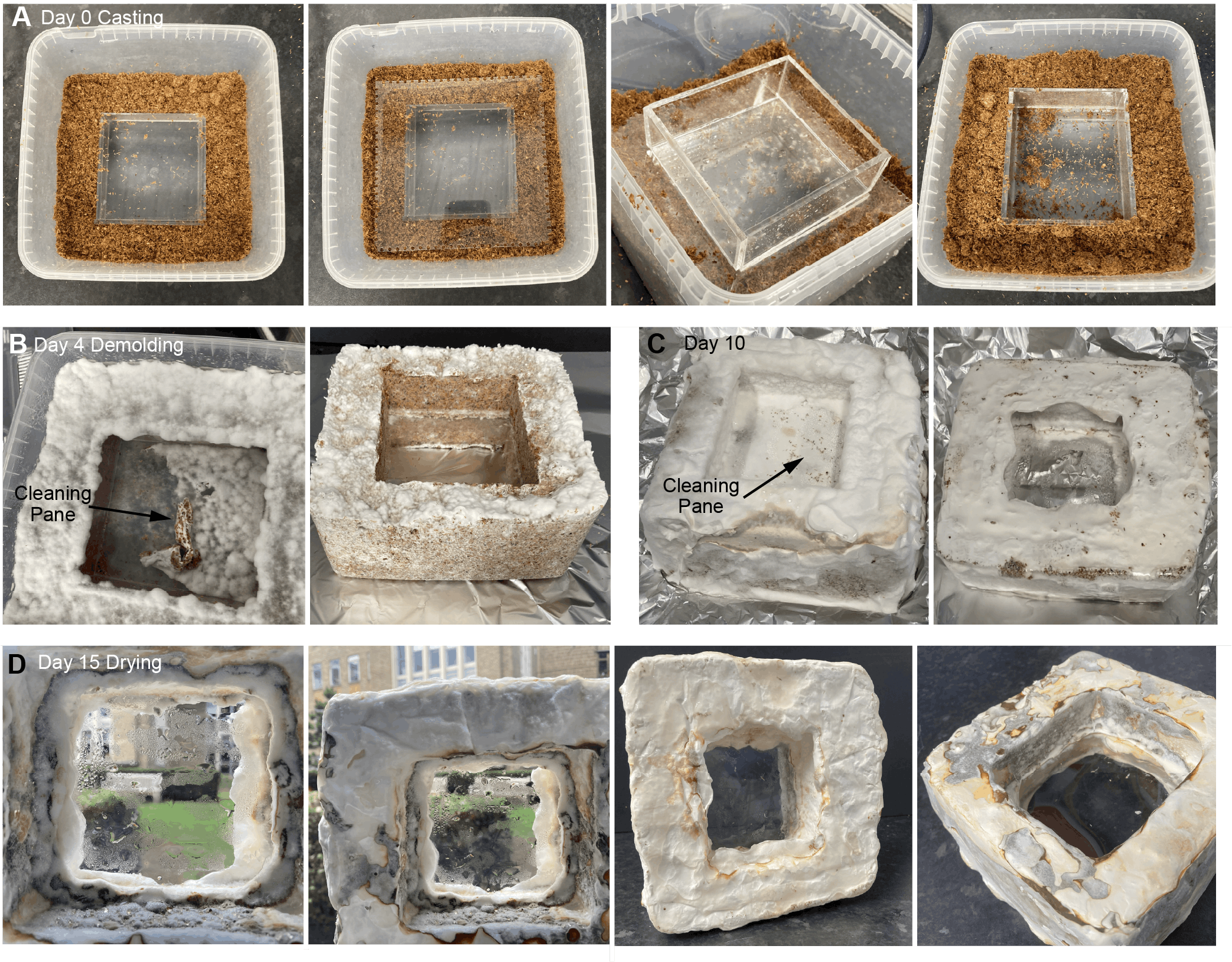}}
    \caption{{\textbf{Window system casting and growth.} \textbf{A} Casting, showing negative bottom mold, PETG pane, negative top mold, and fully cast system. \textbf{B} The window is demolded and mycelium growing on the pane is removed/cleaned. \textbf{C} Pane is again cleaned on Day 10 of growth. \textbf{D} The window system is removed from the growth chamber and dried. }\label{figS24}}
\end{figure}

The casting and growth of the MBC window is shown in Fig. \ref{figS24}. The window uses negative mold inclusion on the bottom to form the window opening. After the bottom mold inclusion is placed, MBC substrate is packed around it to form a nearly flat surface. The PETG pane is placed on top, and is sandwiched between the two negative inclusions. The top portion of the mold is subsequently filled. The full window is 17~cm wide, the opening is 11~cm wide, and each side of the frame is 3~cm wide. The PETG pane is 14~cm wide with a 0.5~mm patterned perimeter region to encourage mechanical bonding with the MBC. Thus, on each side of the 3~cm frame, about 1.5~cm of the MBC thickness is embedded with the PETG, and the other 1.5~cm is a continuous MBC. After casting, the system is grown for 4 days, then demolded and allowed to grow for another 11 days. The window weighs 531~g initially after growth, it is then air dried for 5 days at $25^\circ$, during which time it loses 226~g of water mass (see Fig. 5C). The window is then dried in a constant climate chamber at $50^\circ$C with humidity maintained at 15\%, and loses an additional 22~g in the first 24 hours, additional drying for two days does not change the mass of the system. 

\begin{figure}[H]
    \centering
    \makebox[\textwidth]{\includegraphics[width=1.4\textwidth]
    {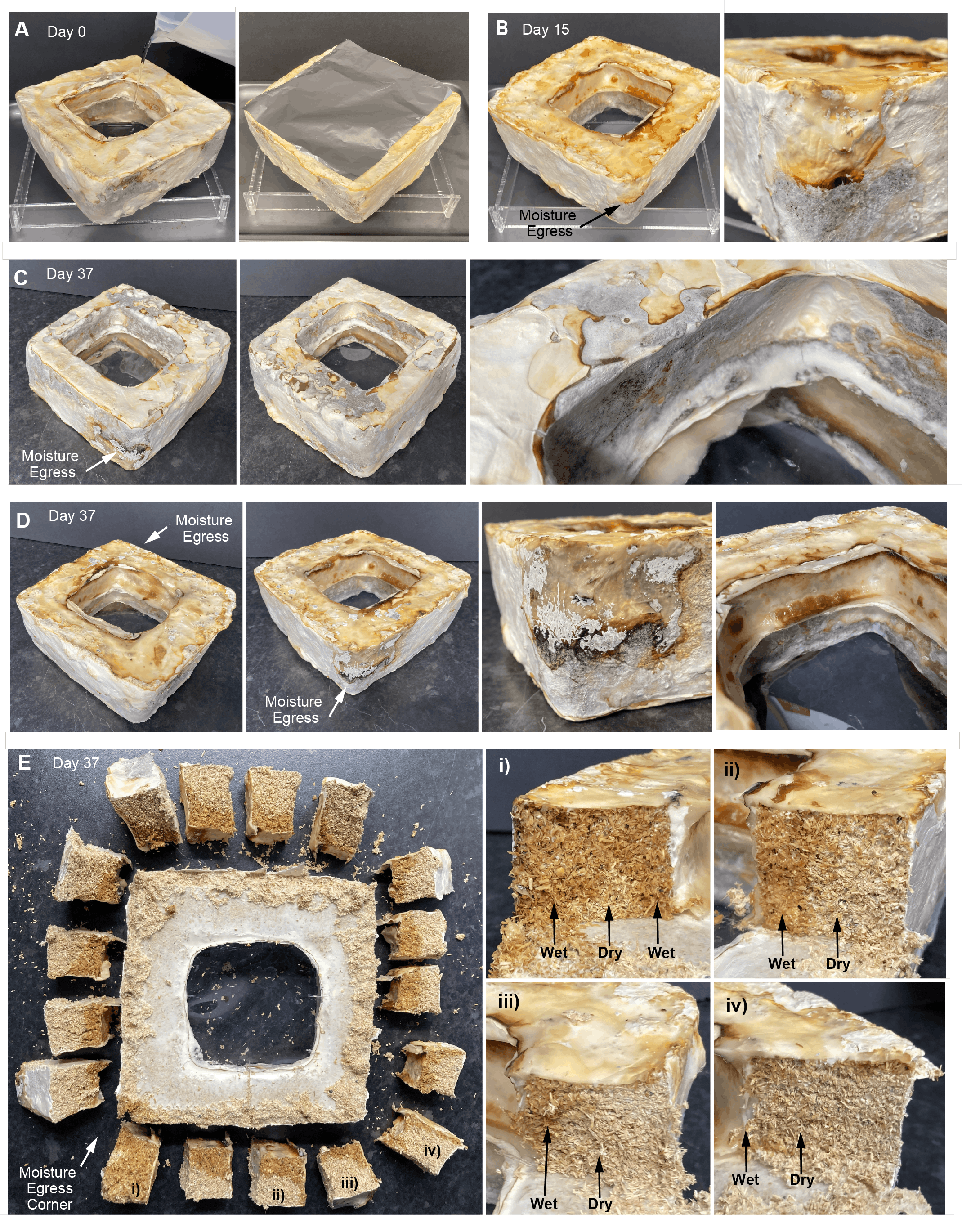}}
    \caption{\textbf{Window system testing and dissection.} \textbf{A} Water is filled in the top window cavity, and the system is covered with a foil. \textbf{B} The top surface of the window becomes wet from capillary action, and the first moisture egress on the side of the window is observed after 15 Days of water testing. \textbf{C} The bottom of the window has remained dry for the entire 37-day test. \textbf{D} The top of the window is wet and shows signs of green mold contamination. \textbf{E} The top of the window frame is dissected, showing some water permeation into the MBC. \label{figS25}}
\end{figure}

The window system is tested by filling one side of the window frame (cavity) with approximately 190~mL of tap water, thus creating a 2.3~cm deep water head above the MBC-PETG interface Fig. \ref{figS25}A. After filling, the cavity is covered with an aluminum foil to minimize evaporation. In the first days, evaporation is insignificant, usually just one or two mL per day. As the top surface becomes wet from capillary action, evaporation slightly increases, but is still minimal. In our last test, we recorded 15 mL of evaporation over 3 days. Days when the window system is inspected and refilled are shown as vertical lines in the plot in Fig. 5C. 

The bottom of the window remains dry for the entire duration of testing. The first sign of water egress occurs on the 15th day of testing, and the egress zone expands over the remainder of the testing period. Signs of contamination (green mold) were first noted on day 34, and testing was concluded on day 37. We dissected the top of the window to evaluate the water absorption into the MBC. The left sub-image of Fig. \ref{figS25}E shows the bottom portion of the window and chunks of the top portion arranged next to their respective locations. At the corner of water egress i), most of the MBC is wet, but a portion at the bottom next to the PETG pane interface has remained dry. In other locations along the perimeter (e.g., ii - iv), only about 1~cm of MBC adjacent to the water was wet.

